\documentclass{article}

\usepackage[T1]{fontenc}
\usepackage[utf8]{inputenc}

\usepackage{amsmath,amssymb,mathtools}
\usepackage{amsthm}
\usepackage{dsfont,mathrsfs}
\usepackage{bm}
\usepackage{microtype}

\usepackage{jheppub}

\usepackage{booktabs,tabularx,array}
\usepackage{enumitem}

\usepackage{xcolor}
\usepackage{bookmark}
\usepackage{hyperref}
\usepackage{multicol,color,longtable}
\definecolor{darkred}{rgb}{0.65,0.15,0}
\definecolor{darkgreen}{rgb}{0.22, 0.36, 0.14}
\definecolor{darkcerulean}{rgb}{0.03, 0.27, 0.49}
\definecolor{oucrimsonred}{rgb}{0.45, 0.0, 0.0}
\hypersetup{pdfborder={0 0 0},colorlinks=true,urlcolor=darkgreen,citecolor=darkcerulean,linkcolor=oucrimsonred,linktocpage=true}
\usepackage[nameinlink,noabbrev]{cleveref}

\usepackage{graphicx}
\usepackage{tikz}
\usetikzlibrary{arrows.meta,fit,patterns,decorations.markings}
\usepackage{pgfplots}
\pgfplotsset{compat=1.18}
\usepgfplotslibrary{colormaps}

\usepackage{braket}
\usepackage{cancel}
\usepackage{ytableau}
\ytableausetup{boxsize=0.5em, centertableaux}

\newcommand{\as}{\alpha '}

\newcommand{\scrA}{\mathscr A}

\newcommand{\Tr}{\operatorname{Tr}}
\newcommand{\Ad}{\operatorname{Ad}}

\newcommand{\diag}{\mathrm{diag}}
\newcommand{\one}{\mathds{1}}

\newcommand{\be}{\begin{equation}}
\newcommand{\ee}{\end{equation}}
\newcommand{\bea}{\begin{eqnarray}}
\newcommand{\eea}{\end{eqnarray}}

\usepackage{pict2e}
\makeatletter
\newcommand{\farsquare}[2]{#1\,{\mathpalette\far@square{#2}}}
\newcommand{\far@square}[2]{
  \mathop{\vcenter{\hbox{
    \sbox\z@{$\m@th#1\sum$}
    \setlength{\unitlength}{0.9\dimexpr\ht\z@+\dp\z@}
    \begin{picture}(1,1)
    \roundjoin
    \polyline(0,0)(0,1)(1,1)(1,0)(0,0)(0,0.5)
    \end{picture}
  }}}\limits_{#1#2}
}
\makeatother

\title{On the bosonic -- type 0 string dualities}
\author{Guillaume Bossard, Emilian Dudas and Antony Wendels}

\affiliation{CPHT, CNRS,
Ecole polytechnique, Institut Polytechnique de Paris,\\
91120 Palaiseau, FRANCE}

\emailAdd{ guillaume.bossard@polytechnique.edu, emilian.dudas@polytechnique.edu, antony.wendels@polytechnique.edu}

\abstract{We clarify the duality between the bosonic string orientifold at the $Spin(32)^2/\mathds{Z}_2^2$ gauge symmetry enhancement point and the type 0A orientifold with 32 D9-branes, originally proposed by Mourad, Sagnotti and one of the authors. Several orientifolds of the bosonic string are compatible with the perturbative spectrum, and we single out the correct one by requiring that the symmetry-protected massive states be realised as D0-brane particles in the type 0A theory. We also compute how the crosscap contribution lifts the mass degeneracy, and identify the discrete symmetries on both sides of the duality. We further revisit the Bergman--Gaberdiel duality between the bosonic string at the same enhancement point and the type 0B orientifold with D9-branes and antibranes of a single type. In particular, we analyse how the D0-branes on the 0B side are related to perturbative states, instanton particles and their bound states on the bosonic side. We find that the two descriptions agree, and that the theory contains no space-time fermions.}
\begin{document}

\begin{flushright}
CPHT-R-R053.122026
\end{flushright}

\maketitle
\flushbottom

\section{Introduction}

Our understanding of string theory beyond perturbation theory relies heavily on dualities. The strong-weak coupling duality conjectured for the heterotic string on $T^6$ \cite{Font:1990,Sen:1994} and its extension to the U-duality of type II strings \cite{HullTownsend:1994} led to the realisation that the strong coupling limit of each ten-dimensional superstring admits a weakly coupled dual description \cite{Witten:1995}. For example, the $Spin(32)/\mathds{Z}_2$ heterotic string is dual to the type I string \cite{Witten:1995,Dabholkar:1995,Hull:1995,Polchinski:1995df}. The evidence for these dualities rests largely on supersymmetry, which drastically constrains the low-energy effective action and protects the masses and degeneracies of BPS states, in particular those of D-branes \cite{Polchinski:1995}. A notable step beyond protected states was taken by Sen, who identified the lightest gauge group spinor of the $Spin(32)/\mathds{Z}_2$ heterotic string, which is stable without being BPS, with a non-BPS D0-particle of type I \cite{Sen:1998tt,Sen:1998ki} carrying a $\mathds{Z}_2$ K-theory charge \cite{Witten:1998cd}.

Much less is known in the absence of supersymmetry. The ten-dimensional non-supersymmetric strings, namely the type 0 theories, their heterotic counterparts \cite{Dixon:1986iz,Seiberg:1986by,Alvarez-Gaume:1986ghj} and their orientifolds \cite{bianchi-sagnotti,Sagnotti:1995ga,Sagnotti:1996qj,Sugimoto:1999tx}, generally have tachyons or dilaton tadpoles and do not admit any protected BPS states (see \cite{Mourad:2017rrl,Basile:2021vxh,Angelantonj:2024tns,Leone:2025mwo,Dudas:2025ubq} for reviews). Several dualities have nevertheless been conjectured. Blum and Dienes used interpolating models to relate the tachyon-free $SO(16)\times SO(16)$ heterotic string to an open string theory \cite{Blum:1997cs,Blum:1997gw}, and Bergman and Gaberdiel proposed that type 0A string theory is a Scherk--Schwarz reduction of M-theory on a circle \cite{Bergman:1999km}. This conjecture has recently been reconsidered, with M-theory taken instead on two circles joined at a point \cite{Baykara:2026gem}.
 Supersymmetry breaking in the M-theory of Ho\v{r}ava and Witten was also realised in the dual type I string theory in \cite{Antoniadis:1998ki}. 

In this paper we study two dualities between the bosonic string and type 0 orientifolds. According to the first, proposed by Bergman and Gaberdiel \cite{Bergman:1997rf,Bergman:1999km}, the bosonic string at the $Spin(32)^2/ \mathds{Z}_2^2$ enhanced symmetry point is dual to the 0B orientifold \cite{bianchi-sagnotti,rome3,Sagnotti:1995ga,Sagnotti:1996qj}. The gauge bosons and the tachyons match on the two sides, and the D1-string of the orientifold carries 32 left-moving and 32 right-moving fermions that reproduce the fermionic description of the sixteen compact bosons. According to the second, proposed by one of us with Mourad and Sagnotti \cite{Dudas:2001wd}, an orientifold of the bosonic string at the same enhanced symmetry point is dual to the 0A orientifold. The bosonic string admits several orientifold involutions and correspondingly several orientifold constructions \cite{augusto,rome1,bianchi-sagnotti,rome3,Sagnotti:1995ga, Sagnotti:1996qj, carlo-review}. We classify the possible models, which generalise the usual geometric orientifold of the bosonic string \cite{Marcus:1986cm,Douglas:1986eu,Weinberg:1987ie}. By matching the stable massive states on both sides, we show that the orientifold entering the duality is the usual geometric one.

These conjectures have been sharpened in several directions. Michishita constructed the D0-particles of the 0B orientifold and showed that one of them transforms as a bi-spinor of the gauge group, matching the corresponding massive perturbative state of the bosonic string \cite{Michishita:1999it}. More recently, the M-theory descriptions of type 0 strings and their orientifolds \cite{Baykara:2026gem,Altavista:2026evd,Altavista:2026brr} were used in \cite{Baykara:2026vdc} to embed both conjectures in a web of dualities and to address the mismatches in the massless spectra. The global gauge group of the 0B orientifold was determined to be $Spin(32)_L \times Spin(32)_R / (\mathds{Z}_2\times \mathds{Z}_2)$ in \cite{Fraiman:2026ltu}, with $\mathds{Z}_2\times \mathds{Z}_2$ the centre of the diagonal subgroup, in agreement with the perturbative gauge group of the bosonic string. We shall write this gauge group $Spin(32)^2/ \mathds{Z}_2^2$ for short. This analysis was extended to all orthogonal and symplectic type 0 orientifolds in \cite{Larotonda:2026jfj}, where the global gauge group of the 0A orientifold with 32 D9-branes of a single type was found to be $SO(32)/\mathds{Z}_2$, in agreement with the bosonic string orientifold.

We first clarify the interpretation of the different D0-particles of the 0B orientifold \cite{Michishita:1999it}. There are three stable D0-particles, which were proposed in \cite{David:2001nq} to correspond respectively to the protected perturbative massive particle of the bosonic string, the instanton particle \cite{Witten:1998cd} and their bound state. We sharpen this proposal and find that there are no spacetime fermions, contrary to the original claim. We also compute the modification of the Kalb--Ramond Bianchi identity on both sides of the duality and find agreement.

We then analyse the D0-particle of the 0A orientifold. We compute the lifting of the mass degeneracy of the symmetry-protected massive perturbative states of the bosonic string orientifold and find perfect agreement with the 0A orientifold. We determine the perturbative $\mathds{Z}_2\times \mathds{Z}_2$ symmetry of the bosonic string orientifold and identify it with $\mathds{Z}_2=\{ 1, (-1)^{F_L}\}$ times the K-theory group of the D0$^+$-brane in the 0A orientifold.

Our results provide further evidence for the web of dualities of non-supersymmetric strings, recently enlarged in \cite{Baykara:2026gem,Baykara:2026vdc}. Many open questions and puzzles remain. In the orientifold of the bosonic string, the Narain moduli must acquire masses. On the bosonic side, there are other enhanced symmetry points with gauge group $Spin(2n)^2 \times Spin(32{-}2n)^2$, and it would be interesting to investigate whether they can have dual type 0 descriptions. On the type 0 side, such gauge groups appear when one includes different types of background D9-branes, but these generically contain spacetime fermions that cannot be realised perturbatively in the bosonic string.

\vskip 2mm

The paper is organised as follows. In Section \ref{Section2} we introduce the main features of the bosonic string compactified at the $Spin(32)^2/ \mathds{Z}_2^2$ enhancement point. We discuss the possible modular invariant partition functions, their lattice interpretation and the part of the low-energy spectrum relevant for the duality checks. In Section \ref{sec:bulk-sphere} we compute tree-level closed string amplitudes and use them to reconstruct the effective action of the fields that play an active role in the dualities. Section \ref{Section4} discusses the Bergman--Gaberdiel duality conjecture between the 0B$/\Omega$ orientifold with $SO(32)^2$ gauge group and the bosonic string compactified at the $Spin(32)^2/ \mathds{Z}_2^2$ enhancement point. We provide further evidence for the duality by matching the Bianchi identities on both sides and by proposing an interpretation of the three stable D0-particles of the 0B orientifold from the viewpoint of the dual bosonic theory.  Section \ref{Section5} contains a general discussion of the symmetry involutions of the bosonic string, their geometric interpretation and the building blocks of the orientifold constructions that use these symmetries as orientifold involutions. Section \ref{Section6} discusses the duality between the type 0A orientifold and an orientifold of the bosonic string, proposed by Mourad, Sagnotti and one of us. We show that, although three different bosonic orientifolds are candidates to match the low-energy spectrum of the 0A orientifold, a closer look at the massive spectrum and at the discrete symmetries singles out a unique bosonic orientifold. We provide striking evidence that crosscap corrections lift the mass degeneracy of the massive but stable states descending from the bi-spinor representations of the gauge group on the bosonic side, and that the lightest of these states precisely match the states obtained by quantising the D0$^+$-brane of the 0A orientifold. This section also contains a check of the matching of the discrete symmetries of the bosonic orientifold with those of the 0A orientifold. The Appendix provides more details on the action of $(-1)^{F_L}$ in the 0A orientifold. 

\section{The bosonic string compactified at the \texorpdfstring{$Spin(32)^2/ \mathds{Z}_2^2$}{Spin(32)2/Z22}  enhancement point}
\label{Section2} 
Let us denote by $D_{16}$ the root lattice of $SO(32)$ and by $D_{16}^*$ its weight lattice, with conjugacy classes $\{ 0,v,s,c\}$, where $v$, $s$, $c$ are the highest weight vectors of the vector, chiral spinor and anti-chiral spinor representations. We take the torus metric $G = \frac12 C_{D_{16}}$, with $C_{D_{16}}$ the Cartan matrix  of $D_{16}$, and the  $B$ field such that $G + B \in GL(16,\mathds{Z})$ \cite{nsw}. The Narain lattice then decomposes as \cite{Englert:1985ws,narain,Elitzur:1986ye}
\begin{equation}
\Gamma_{(16,16)}=\{(p_L,p_R)\in D_{16}^*\oplus D _{16}^*\;:\;p_L-p_R\in D_{16}\}  \ , \label{bos1} 
\end{equation}
where $p_{L}$ ($p_{R}$) are the left (right) momenta. One may define $D_{16}$ in the standard Euclidean basis $\{e_I\}$ of $\mathds{R}^{16}$, in which case $p = \sum_{I} n^I e_I\in D_{16}$ is a lattice vector satisfying $n^I \in \mathds{Z}$ and $\sum_I n^I$ even, while $v = e_1$, $s= \sum_I \tfrac12 e_I$ and $c = \sum_I \tfrac12 e_I - e_{16}$.

In what follows, for simplicity, we do not write explicitly the integrals over the moduli of the various surfaces and the factor coming from the integral over the noncompact momenta. The torus partition function is then given by
\begin{equation}
{\cal T} = \Bigl( |O_{32}|^2 + |V_{32}|^2 + |S_{32}|^2 + 
|C_{32}|^2 \Bigr) \frac{1}{|\eta^8|^2} \ , \label{bos2}    
\end{equation}
where $O_{32},V_{32},S_{32},C_{32}$ are the affine $Spin(32)$ characters, given by the corresponding Narain lattice sums divided by $\eta^{16}$,
\be O_{32} = \frac{\sum_{p\in D_{16}} q^{ \frac12 p^2}}{\eta^{16}}\; , \  V_{32} = \frac{\sum_{p\in D_{16}} q^{ \frac12 (p+v)^2}}{\eta^{16}}\; , \  S_{32} = \frac{\sum_{p\in D_{16}} q^{ \frac12 (p+s)^2}}{\eta^{16}}\; , \  C_{32} = \frac{\sum_{p\in D_{16}} q^{ \frac12 (p+c)^2}}{\eta^{16}}\; . \ee

The gauge group is $Spin(32)_L \times  Spin(32)_R / (\mathds{Z}_2\times \mathds{Z}_2)$, which we shall write $Spin(32)^2 / \mathds{Z}_2^2$ for short, where $\mathds{Z}_2^2$ is the diagonally embedded centre.

The spectrum for the states in all conjugacy classes consists of spacetime bosons, with masses given by
\begin{equation}
M^2 =  \frac{2}{\alpha'} \left( - 1 + \frac{p_L^2}{2} + N_L \right) +
\frac{2}{\alpha'} \left( - 1 + \frac{p_R^2}{2} + N_R \right) 
\ , \label{bos4} 
\end{equation}
where $N_L$ ($N_R$) is the left (right) oscillator number. The `low-energy spectrum' of closed strings\footnote{We count the tachyons as part of the low-energy spectrum, although their masses are of the order of the string scale.} derived from the partition function \eqref{bos2} is displayed in Table \ref{table1}. We also include the massive bi-spinors, which are the lightest states in their respective sectors and are stable particles, protected by the  $\mathds{Z}_2\times \mathds{Z}_2$ centre symmetry.
\begin{table}[t]
\centering
\renewcommand{\arraystretch}{1.6}
\begin{tabular}{l c c c}
\toprule
State & Gauge representation & $(p_L^2,p_R^2,N_L,N_R)$ & $M^2$ \\
\midrule
Tachyon $T$ & $(\mathbf{1},\mathbf{1})$ & $(0,0,0,0)$ & $-\frac{4}{\alpha'}$ \\
Tachyons $V$ & $\left(\,\ydiagram{1}\,,\,\ydiagram{1}\,\right)$ & $(1,1,0,0)$ & $-\frac{2}{\alpha'}$ \\
Gauge bosons $A_{\mu\,L,R}$ & $\left(\,\ydiagram{1,1}\,,\mathbf{1}\right)\oplus \left(\mathbf{1},\,\ydiagram{1,1}\,\right)$ & $(2,0,0,1)$ and $(0,2,1,0)$ & $0$ \\
$g_{\mu\nu},\ B_{\mu\nu},\ \varphi$ & $(\mathbf{1},\mathbf{1})$ & $(0,0,1,1)$ & $0$ \\
Narain moduli $\Phi $ & $\left(\,\ydiagram{1,1}\,,\,\ydiagram{1,1}\,\right)$ & $(2,2,0,0)$ & $0$ \\
Bi-spinors $S,C$ & $( {\bf s} , {\bf s}) \oplus ( {\bf c} , {\bf c}) $  & $ (4,4,0,0)$ & $ \frac{4}{\alpha'}$ \\
\bottomrule
\end{tabular}
\caption{Closed string spectrum for the bosonic string at the $Spin(32)^2/ \mathds{Z}_2^2$ enhanced symmetry point.}
\label{table1}
\end{table}

There is an inequivalent $(Spin(32)/ \mathds{Z}_2)^2$ enhanced symmetry point obtained by taking $G$ to be half the Gram matrix of the self-dual lattice $D_{16+} = D_{16} \cup ( D_{16} + s)$ and $B$ such that $G+B$ has integer entries, with partition function 
\begin{equation}
{\cal T} = \bigl|O_{32} + S_{32}\bigr|^2   \frac{1}{|\eta^8|^2} \ , \label{bos6}    
\end{equation}
and one may also rewrite \eqref{bos2} and \eqref{bos6} using the outer automorphism of the root lattice $D_{16}$ that exchanges $s$ and $c$, for example 
\begin{equation}
{\cal T} = \Bigl( |O_{32}|^2 + |V_{32}|^2 + S_{32} \overline{C_{32}}
+ C_{32}  \overline{S_{32}}  \Bigr) \frac{1}{|\eta^8|^2} \ . \label{bos5}   
\end{equation}
This last model is related by T-duality to \eqref{bos2}.  
As we shall discuss in this paper, it is \eqref{bos2} that appears on the bosonic side of the duality conjectured in \cite{Dudas:2001wd}.

\section{Sphere amplitudes and the bulk effective action}
\label{sec:bulk-sphere}

In this section we compute the sphere three-point amplitudes of the bosonic string compactified at the $Spin(32)^2/\mathds{Z}_2^2$ enhancement point and reconstruct the corresponding cubic effective action in ten dimensions. The effective action of toroidally compactified bosonic strings has been extensively studied in the literature \cite{Maharana:1992my}, including at points of enhanced gauge symmetry \cite{Aldazabal:2016Enhancement,Cagnacci:2017Tori}. Early investigations of the closed string tachyon potential include \cite{Kostelecky:1990Closed,Tseytlin:1991Tachyon, Belopolsky:1994CSFT,Belopolsky:1995Potential}, with further developments in the framework of closed string field theory \cite{Yang:2005Marginal,Yang:2005Vacuum,Yang:2005Rolling}. More recently, tachyon couplings in the bosonic string effective action have been reconsidered from the perspective of S-matrix elements and T-duality in \cite{Garousi:2026nvz,Garousi:2026FourDerivative, Garousi:2026sxb,Garousi:2026Expansion}. Here we also include the interactions of the bi-vector tachyon and the massive bi-spinor states that will be relevant for the duality tests discussed below.

\subsection{Worldsheet and spacetime conventions}
\label{subsec:bulk-conventions}
We use $\mu,\nu=0,\ldots,9$ for the noncompact directions and we take all momenta to be incoming. The indices $I,K$ and $\bar J,\bar L$ correspond to the two vector representations of $SO(32)^2$ of dimension $32$, while $a,b,c$ and $\bar a,\bar b,\bar c$ correspond to the two adjoint representations of dimension $496$. The Hermitian, antisymmetric generators satisfy
\begin{equation}
 [T^a,T^b]=i f^{ab}{}_{c}T^c,\qquad \Tr_{\mathbf{32}}(T^aT^b)=2\delta^{ab},\qquad (T^a)^\intercal=-T^a,\qquad (t^a)_{bc}=-i f^{abc},
 \label{eq:bulk-generators}
\end{equation}
where $t^a$ are the generators in the adjoint representation. The right generators are defined in the same way. The noncompact free fields and the level-one currents obey the following OPEs
\begin{align}
 \langle X^\mu(z,\bar z)X^\nu(w,\bar w)\rangle&=-\frac{\alpha'}2\eta^{\mu\nu}\ln|z-w|^2\; ,\\
 J^a(z)J^b(w)&\sim\frac{\delta^{ab}}{(z-w)^2}+\frac{i f^{ab}{}_{c}J^c(w)}{z-w}\; ,\\
 J^a&=\frac12(T^a)_{IJ}:\lambda^I\lambda^J: \; ,\qquad \lambda^I(z)\lambda^K(w)\sim\frac{\delta^{IK}}{z-w}\; ,\\
 J^a(z)\lambda^I(w)&\sim-\frac{(T^a)^I{}_{K}\lambda^K(w)}{z-w}\; .
 \label{eq:bulk-current-primary}
\end{align}
Similar OPEs hold in the antiholomorphic sector. The matter vertex operators are given by
\begin{align}
 V_L^a&=-\frac{i}{2\pi}\sqrt{\frac2{\alpha'}}:J^a\epsilon\cdot\bar\partial X e^{ik\cdot X}:,& V_R^{\bar a}&=-\frac{i}{2\pi}\sqrt{\frac2{\alpha'}}:\epsilon\cdot\partial X\bar J^{\bar a}e^{ik\cdot X}:\; ,\nonumber\\
 V_\Phi^{a\bar b}&=\frac{1}{2\pi}:J^a\bar J^{\bar b}e^{ik\cdot X}:,& V_V^{I\bar J}&=i\frac{1}{2\pi}:\lambda^I\bar\lambda^{\bar J}e^{ik\cdot X}:\; ,\nonumber\\
 V_T&=\frac{1}{2\pi}e^{ik\cdot X},& V_{\rm NS}&=\frac{1}{\pi\alpha'}\epsilon_{\mu\nu}:\partial X^\mu\bar\partial X^\nu e^{ik\cdot X}: \; ,\nonumber\\
 V_S^{\alpha \bar \beta}&=\frac{1}{2\pi}:S^{\alpha}\bar S^{\bar \beta}e^{ik\cdot X}:,& V_C^{\alpha \bar \beta}&=\frac{1}{2\pi}:C^{\alpha}\bar C^{\bar \beta}e^{ik\cdot X}:\; ,
 \label{eq:bulk-vertices}
\end{align}
where $S^\alpha$, $C^{\alpha}$, $\bar S^{\bar \beta}$, and $\bar C^{\bar \beta}$ are the internal chiral spin fields of $SO(32)_1$. The mass-shell conditions are $k^2=-m_X^2$, with
\begin{equation}
 m_T^2=-\frac4{\alpha'}\; ,\qquad m_V^2=-\frac2{\alpha'}\; ,\qquad m_\Phi^2=0\; ,\qquad m_S^2=m_C^2=\frac4{\alpha'}\; .
 \label{eq:bulk-masses}
\end{equation}
The gauge vectors satisfy $k^2=k\cdot\epsilon=0$, while for the NS-NS tensor $k^2=0$ and $k^\mu\epsilon_{\mu\nu}=k^\nu\epsilon_{\mu\nu}=0$. We use the linearised string-frame metric $G_{\mu\nu}=\eta_{\mu\nu}-2h_{\mu\nu}$ and the two-form $B_{\mu\nu}=2b_{\mu\nu}$. The graviton polarisation is transverse and traceless, and the dilaton polarisation can be taken to be $-\frac14(\eta_{\mu\nu}-k_\mu n_\nu-k_\nu n_\mu)$, with $n^2=0$ and $k\cdot n=1$.

The sphere three-point amplitude is defined by
\begin{equation}
 \scrA_{123}=C_S\langle c\bar cV_1\,c\bar cV_2\,c\bar cV_3\rangle_{S^2}=\Delta_{10}\,\mathcal A_{123}\; ,\qquad \Delta_{10}=(2\pi)^{10}\delta^{(10)}(k_1+k_2+k_3)\; ,
 \label{eq:bulk-amplitude-def}
\end{equation}
where $\mathcal A$ is the reduced amplitude. The ghost and nonzero-mode exponential correlators are $|z_{12}z_{23}z_{13}|^2$ and $\prod_{i<j}|z_{ij}|^{\alpha'k_i\cdot k_j}$, respectively. We use the canonical sphere normalisation obtained by factorising the sphere four-point amplitude into two sphere three-point amplitudes
\begin{equation}
 C_S=\frac{32\pi^3}{\alpha'\kappa_{10}^2}\; .
 \label{eq:bulk-normalization}
\end{equation}
The ten-dimensional gravitational coupling is defined through the coefficient $1/(2\kappa_{10}^2)$ of the Einstein--Hilbert action. With our compactification conventions,
\begin{equation}
 \mathrm{Vol}( T^{16})=2^9\pi^{16}(\alpha')^8\; ,\qquad \kappa_{10}=2^{13/2}\pi^{7/2}(\alpha')^2g_s\; .
\end{equation}

\subsection{Sphere three-point amplitudes}
The scalar amplitudes follow from the current algebra and the internal two- and three-point functions. For the light scalars we obtain
\begin{align}
 \mathcal A_{TTT}&=\frac{C_S}{(2\pi)^3},& \mathcal A_{VVV}&=0,\nonumber\\
 \mathcal A_{VVT}^{I\bar J,K\bar L}&=\frac{C_S}{(2\pi)^3}\delta^{IK}\delta^{\bar J\bar L},& \mathcal A_{T\Phi\Phi}^{a\bar a,b\bar b}&=\frac{C_S}{(2\pi)^3}\delta^{ab}\delta^{\bar a\bar b},\nonumber\\
 \mathcal A_{VV\Phi}^{I\bar J,K\bar L,a\bar b}&=\frac{C_S}{(2\pi)^3}(T^a)^{IK}(T^{\bar b})^{\bar J\bar L},& \mathcal A_{\Phi^3}^{a\bar a,b\bar b,c\bar c}&=-\frac{C_S}{(2\pi)^3} f^{abc}f^{\bar a\bar b\bar c}.
 \label{eq:bulk-scalar-amplitudes}
\end{align}
The vanishing of the $VVV$ amplitude follows from the odd number of fermions in each chiral sector. For the massive bi-spinors, the singlet tachyon couples through the internal two-point function, giving $\mathcal A_{TSS}^{\alpha\bar\beta,\gamma\bar\delta}=\frac{C_S}{(2\pi)^3}\delta^{\alpha\gamma}\delta^{\bar\beta\bar\delta}$ and similarly for $C$. The current Ward identity gives the three-point function
\begin{equation}
 \mathcal A_{\Phi SS}^{IJ\bar K\bar L,\alpha\bar\beta,\gamma\bar\delta}=-\frac{C_S}{32\pi^3}\,\Gamma^{IJ}_{\alpha\gamma}\Gamma^{\bar K\bar L}_{\bar\beta\bar\delta}\; ,
 \label{PhiSS}
\end{equation}
where $\Gamma^{IJ}=\frac12[\Gamma^I,\Gamma^J]$ is restricted to the appropriate chirality. An analogous expression holds for $\Phi CC$.

For the gauge-vector amplitudes, we define the kinematic factors
\begin{align}
 K_1={}&(\epsilon_1\cdot\epsilon_2)(\epsilon_3\cdot k_1)+(\epsilon_2\cdot\epsilon_3)(\epsilon_1\cdot k_2)+(\epsilon_3\cdot\epsilon_1)(\epsilon_2\cdot k_3)\; ,\nonumber\\
 K_3={}&(\epsilon_1\cdot k_2)(\epsilon_2\cdot k_3)(\epsilon_3\cdot k_1)\; ,\nonumber\\
 Q_{23}={}&(k_2\cdot k_3)(\epsilon_2\cdot\epsilon_3)-(\epsilon_2\cdot k_3)(\epsilon_3\cdot k_2)\; .
 \label{eq:bulk-Q23}
\end{align}
The three-vector amplitudes are
\begin{align}
 \mathcal A_{LLL}^{abc}&=-i\frac{C_S}{(2\pi)^3}\sqrt{\frac{\alpha'}2}f^{abc}\left(K_1+\frac{\alpha'}2 K_3\right)\; ,\label{eq:bulk-LLL}\\
 \mathcal A_{R-RR}^{\bar a\bar b\bar c}&=-i\frac{C_S}{(2\pi)^3}\sqrt{\frac{\alpha'}2}f^{\bar a\bar b\bar c}\left(K_1+\frac{\alpha'}2 K_3\right)\; ,\qquad \mathcal A_{LLR}=\mathcal A_{LR-R}=0\; .
\end{align}
With the scalar at position one, the amplitudes coupling two vectors to $T$ or $\Phi$ are
\begin{align}
 \mathcal A_{TA_LA_L}^{ab}&=\frac{\alpha'C_S}{16\pi^3}\delta^{ab}Q_{23}\; ,& \mathcal A_{TA_RA_R}^{\bar a\bar b}&=\frac{\alpha'C_S}{16\pi^3}\delta^{\bar a\bar b}Q_{23},&\mathcal A_{TA_LA_R}&=0\; ,\nonumber\\
 \mathcal A_{\Phi A_L A_R}^{a\bar a,b,\bar c}&=\frac{\alpha'C_S}{16\pi^3}\delta^{ab}\delta^{\bar a\bar c}Q_{23}\; ,& \mathcal A_{\Phi A_LA_L}&=0,& \mathcal A_{\Phi A_RA_R}&=0\; .
 \label{eq:bulk-PhiLR}
\end{align}

For the coupling of the singlet tachyon to two NS-NS tensors at positions two and three, the mass-shell conditions give $k_2\cdot k_3=2/\alpha'$. The amplitude is
\begin{equation}
 \mathcal A_{T{\rm NS}_2{\rm NS}_3}=\frac{C_S}{(2\pi)^3}\,\epsilon_{2\mu\nu}\epsilon_{3\rho\sigma}M^{\mu\rho}M^{\nu\sigma},\qquad M^{\mu\rho}=\eta^{\mu\rho}-\frac{\alpha'}2 k_3^\mu k_2^\rho\; .
 \label{eq:bulk-TNS-NS}
\end{equation}
It is transverse, $k_{2\mu}M^{\mu\rho}=M^{\mu\rho}k_{3\rho}=0$, and therefore invariant under the gauge transformations of both external tensors. For the physical NS-NS polarisations this gives
\begin{align}
 \mathcal A_{Tbb}&=-\frac{2}{3\kappa_{10}^2}(db_2)_{\mu\nu\rho}(db_3)^{\mu\nu\rho},\label{eq:bulk-Tbb}\\
 \mathcal A_{T\varphi\varphi}&=\frac{C_S}{16\pi^3},\qquad \mathcal A_{Thb}=\mathcal A_{T\varphi b}=\mathcal A_{Th\varphi}=0\; ,\label{eq:bulk-Tvarphivarphi}\\
 \mathcal A_{Thh}&=\frac{\alpha'}{4\kappa_{10}^2}R_{2\mu\nu\rho\sigma}R_3^{\mu\nu\rho\sigma}\; .
 \label{eq:bulk-Thh}
\end{align}
Here $(db_i)_{\mu\nu\rho}=3\partial_{[\mu}b_{i\nu\rho]}$ and $R_i$ is the linearised curvature of the graviton with polarisation $h_i$.

Finally, the coupling of the two-form to two vectors of the same chirality is obtained from the NS-NS-vector-vector amplitude. Its two-derivative part for a left vector pair is
\begin{align}
 \mathcal A_{{\rm NS} A_L A_L}^{ab}\big|_{\partial^2}&=-\frac{\as C_S}{16\pi^3}\delta^{ab}\epsilon_{\mu\nu}k_2^\mu\mathcal K^\nu,\nonumber\\
 \mathcal K^\nu&=(\epsilon_2\cdot\epsilon_3)k_2^\nu+(\epsilon_2\cdot k_3)\epsilon_3^\nu-(\epsilon_3\cdot k_2)\epsilon_2^\nu,
 \label{eq:bulk-epsAA}
\end{align}
with the transpose of the NS-NS polarisation for a right vector pair. For an antisymmetric polarisation the four-derivative contribution vanishes and one finds
\begin{align}
 \mathcal Q_B&=b_{\mu\nu}k_2^\mu\left[(\epsilon_2\cdot k_3)\epsilon_3^\nu-(\epsilon_3\cdot k_2)\epsilon_2^\nu\right],\nonumber\\
 \mathcal A_{BA_L A_L}^{ab}&=-\frac{2}{\kappa_{10}^2}\delta^{ab}\mathcal Q_B\; ,\qquad \mathcal A_{BA_R A_R}^{\bar a\bar b}=+\frac{2}{\kappa_{10}^2}\delta^{\bar a\bar b}\mathcal Q_B\; ,\qquad \mathcal A_{BA_L A_R}=0\; .
 \label{eq:bulk-BAA}
\end{align}

\subsection{Cubic interactions and the string field theory prescription}
\label{subsec:bulk-scalars}
The sphere amplitudes determine the cubic couplings only up to terms proportional to the linearised equations of motion, which can be removed by field redefinitions. In particular, the separation between the tachyon potential and the derivative interactions depends on the choice of field variables, as already emphasised in \cite{Tseytlin:1991Tachyon}. In order to specify an off-shell continuation of the scalar interactions, we adopt the elementary cubic vertex of closed string field theory (CSFT) \cite{Zwiebach:1992CSFT}, with the local coordinates of \cite{Belopolsky:1994CSFT}. The punctures can be chosen at $z_i=e^{\pm i\pi/3},-1$, with $|z_{ij}|=\sqrt3$ and common mapping radius $4/3$.

The scalars $T$, $V$, $\Phi$, $S$ and $C$ are described by the vertex operators \eqref{eq:bulk-vertices}, built from a primary of the internal conformal field theory of weights $(h_X,h_X)$. These operators are primary for all momenta, and the ghost-dressed vertex has total scaling dimension $2h_X-2+\alpha'k^2/2=\alpha'(k^2+m_X^2)/2$. The off-shell three-point vertex of three such fields therefore differs from the internal three-point coefficient times $C_S$ only by the conformal factor
\begin{equation}
 \mathcal R^{-\frac{\alpha'}2\sum_i(k_i^2+m_i^2)}\; ,\qquad \mathcal R=\frac{3\sqrt3}{4}\; .
\end{equation}
We thus introduce the hatted fields
\begin{equation}
 \widehat X=e^{\lambda(\Box-m_X^2)}X\; ,\qquad \lambda=\frac{\alpha'}2\log\mathcal R\; ,\qquad \Box=\eta^{\mu\nu}\partial_\mu\partial_\nu\;  .
 \label{eq:bulk-dressing}
\end{equation}
In particular,
\begin{equation}
 \widehat T=\mathcal R^2 e^{\lambda\Box}T\; ,\qquad \widehat V=\mathcal R e^{\lambda\Box}V\; ,\qquad \widehat\Phi=e^{\lambda\Box}\Phi\; ,\qquad (\widehat S,\widehat C)=\mathcal R^{-2}e^{\lambda\Box}(S,C)\; .
\end{equation}
The quadratic terms are not dressed. For example, the elementary cubic tachyon interaction is $4\widehat T^3/(3\alpha')$, which fixes both the non-derivative interaction and its derivative corrections in these coordinates.

This prescription does not extend to the gauge fields and the NS-NS fields. Their vertex operators are primary off-shell only for transverse polarisations, whereas the field strengths $F_{L,R}$ and $H$ and the Riemann tensor involve all the polarisations. Moreover, the component fields of CSFT are related to the conventional gauge and metric variables by nonlinear field redefinitions \cite{Ghoshal:1991Gauge,Yang:2005Vacuum}. Dressing the field strengths and the curvature as in \eqref{eq:bulk-dressing} would therefore not reproduce the off-shell CSFT vertices. For example, for transverse polarisations the CSFT coupling of the tachyon to two massless tensors is given by \eqref{eq:bulk-TNS-NS} multiplied by the conformal factor above, and it agrees with the curvature coupling \eqref{eq:bulk-Thh} only for $k_2\cdot k_3=2/\alpha'$. For the cubic couplings involving gauge fields or NS-NS fields we therefore use the undressed field-strength and curvature representatives of the on-shell amplitudes. At cubic order this is a choice of field basis, since $\widehat X-X$ is proportional to the linearised equation of motion of $X$. We also retain the ordinary covariant completion of the two-derivative kinetic terms.

\subsection{The bulk effective action}
\label{subsec:bulk-result}
We write the action in the string frame as
\begin{equation}
 S=\frac1{2\kappa_{10}^2}\int d^{10}x\sqrt{-G}e^{-2\varphi}\,(\mathcal L_0+\mathcal L_{T,V}+\mathcal L_{S,C}+\ldots).
 \label{eq:bulk-action-def}
\end{equation}
The Yang--Mills coupling, fixed by the $K_1$ term in \eqref{eq:bulk-LLL} with the gauge kinetic term $-(F_L^2+F_R^2)/2$, is
\begin{equation}
 g_{10}=-\frac{\kappa_{10}^2C_S}{16 \pi^3}\sqrt{\frac{\alpha'}2}=-\sqrt{\frac2{\alpha'}},\qquad F_{L\mu\nu}^a=2\partial_{[\mu}A_{L\nu]}^a+g_{10}f^{abc}A_{L\mu}^bA_{L\nu}^c,
 \label{eq:bulk-g10}
\end{equation}
and similarly for $F_R$. The scalar matrices transform as $V\mapsto U_L VU_R^{-1}$ and $\Phi\mapsto\Ad_{U_L}\Phi\Ad_{U_R}^{-1}$, with covariant derivatives
\begin{align}
 D_\mu V&=\partial_\mu V-i g_{10}A_{L\mu}^aT^a V+i g_{10} V A_{R\mu}^{\bar a}T^{\bar a},\nonumber\\
 D_\mu\Phi&=\partial_\mu\Phi-i g_{10}A_{L\mu}^at^a\Phi+i g_{10}\Phi A_{R\mu}^{\bar a}t^{\bar a}.
 \label{eq:bulk-covder}
\end{align}
The amplitudes \eqref{eq:bulk-BAA} fix the Chern--Simons completion of the three-form. In differential-form notation, with $A_L=-ig_{10}A_{L\mu}^aT^a dx^\mu$ and similarly for $A_R$, we have
\begin{equation}
 H=dB+\frac{\alpha'}4\left[\omega_3(A_L)-\omega_3(A_R)\right],\qquad \omega_3(A)=\Tr_{\mathbf{32}}\left(A\wedge dA+\frac23 A\wedge A\wedge A\right).
 \label{eq:bulk-H-def}
\end{equation}
Here $B=\frac12B_{\mu\nu}dx^\mu\wedge dx^\nu$ and $H=\frac1{3!}H_{\mu\nu\rho}dx^\mu\wedge dx^\nu\wedge dx^\rho$. In fact, $\omega_3(A)=-2g_{10}^2 A^a\wedge dA^a+\mathcal O(A^3)$, where $A^a=A_\mu^a dx^\mu$, so that the cubic term in $-H^2/12$ reproduces \eqref{eq:bulk-BAA}. The variation of the Chern--Simons forms under gauge transformations is compensated by that of $B$. The gauge-invariant three-form satisfies
\begin{equation}
 dH=\frac{\alpha'}4\Tr_{\mathbf{32}}\left(F_L\wedge F_L-F_R\wedge F_R\right),\qquad F_{L,R}=dA_{L,R}+A_{L,R}\wedge A_{L,R}.
 \label{csbos}
\end{equation}

In contrast to the type 0 string, the bosonic string has a non-vanishing tachyon-graviton-graviton amplitude \eqref{eq:bulk-Thh}, which is reproduced by a coupling of the form $\alpha' T R_{\mu\nu\rho\sigma}R^{\mu\nu\rho\sigma}$ \cite{Tseytlin:1991Tachyon, Klebanov:1998yya}. Upon dimensional reduction, this $TR^2$ term gives rise to a coupling of the form $\alpha' T\,\Tr(D^\mu D^\nu \Phi D_\mu D_\nu \Phi^\intercal)$. On-shell, where $k_2\cdot k_3=2/\alpha'$, the latter is equivalent to the non-derivative coupling $\frac{4}{\alpha'}T\,\Tr(\Phi\Phi^\intercal)$ determined by $\mathcal A_{T\Phi\Phi}$ in \eqref{eq:bulk-scalar-amplitudes}, but we keep the derivative coupling, which ensures that the tachyon extremum does not depend on the value of the Narain moduli. This is the only scalar coupling for which we depart from the CSFT vertex of Section \ref{subsec:bulk-scalars}, and we therefore write it without dressing.

A different prescription has recently been proposed by Garousi \cite{Garousi:2026nvz,Garousi:2026Expansion}, according to which the bulk effective action of the bosonic string contains only interactions involving an even number of tachyon fields. This prescription amounts to expanding the poles whose factorisation requires vertices involving an odd number of tachyons. The corresponding four- and six-derivative couplings have been investigated in \cite{Garousi:2026FourDerivative,Garousi:2026sxb}.

In the following we do not adopt this prescription and retain both even and odd powers of the singlet tachyon $T$ in the potential. In particular, we keep the cubic interactions $T^3$ and $T\Tr(VV^\intercal)$ dictated by our choice of the elementary CSFT vertex.

Putting the above results together, the light-field Lagrangian is
\begin{align}
 \mathcal L_0=&\,R+4\partial_\mu\varphi\partial^\mu\varphi-\frac1{12}H^2-\frac12(F_L^2+F_R^2)-\Tr(D_\mu\Phi D^\mu\Phi^\intercal)\nonumber\\
 &-\frac4{3\as}f^{abc}f^{\bar a\bar b\bar c}\widehat\Phi^{a\bar a}\widehat\Phi^{b\bar b}\widehat\Phi^{c\bar c}-2\Phi^{a\bar b}F_{L\mu\nu}^aF_R^{\bar b\mu\nu}-\frac{\alpha'g_{10}}6(F_L^3+F_R^3)\, ,
 \label{eq:bulk-reconstructed}
\end{align}
where $H^2=H_{\mu\nu\rho}H^{\mu\nu\rho}$, $F_L^2=F_{L\mu\nu}^aF_L^{a\mu\nu}$, $F_L^3=f^{abc}F^a_{L\mu}{}^\nu F^b_{L\nu}{}^\rho F^c_{L\rho}{}^\mu$, with analogous definitions for $F_R$.

The tachyonic part is subject to the ambiguity discussed in Section \ref{subsec:bulk-scalars}. On-shell, $\Box T=- \frac{4}{\alpha'}T$ and similarly for $V$, so that the cubic interactions can be reshuffled between the potential and the derivative terms. With our prescription, the tachyonic part of the Lagrangian reads
\begin{align}
  \mathcal L_{T,V}=& -\partial_\mu T \partial^\mu T - \Tr(D_\mu V D^\mu V^\intercal) + \frac4{\as}T^2 + \frac2{\as}\Tr(VV^\intercal) \nonumber\\
  & + T \Big[\frac{\as}{4}R_{\mu\nu\rho\sigma}R^{\mu\nu\rho\sigma}-\frac16 H^2- F_L^2- F_R^2+\as \Tr(D^\mu D^\nu\Phi D_\mu D_\nu \Phi^\intercal) \Big] \nonumber\\
  & +\widehat T \Big[\frac{4}{3\as}\widehat{T}^2+\frac{4}{\as}\Tr(\widehat{V}\widehat{V}^\intercal)  \Big] +\frac4{\as}\widehat\Phi^{a\bar b}(T^a)_{IK}(T^{\bar b})_{\bar J\bar L}\widehat V^{I\bar J}\widehat V^{K\bar L}\, .
  \label{eq:bulk-tachyonic}
\end{align}

For the massive bi-spinors the terms relevant to the couplings considered here are
\begin{align}
 \mathcal L_{S,C}={}&-\Tr(D_\mu S D^\mu S^\intercal+D_\mu C D^\mu C^\intercal)-\frac4{\alpha'}\Tr(SS^\intercal+CC^\intercal)\nonumber\\
 &+\frac4{\alpha'}\widehat T\Tr(\widehat S\widehat S^\intercal+\widehat C\widehat C^\intercal)\nonumber\\
 &+\frac1{4\alpha'}\widehat\Phi_{IJ,\bar K\bar L}\Tr\left(\Gamma^{IJ}\widehat S\Gamma^{\bar K\bar L}\widehat S^\intercal+\Gamma^{IJ}\widehat C\Gamma^{\bar K\bar L}\widehat C^\intercal\right)\,.
 \label{eq:bulk-PhiSS-action}
\end{align}
The covariant derivatives are defined as for $V$ with the spinorial generators, and the gamma matrices are projected to their chiral (anti-chiral) components by the bi-spinors. In the vector-index notation for $\Phi$ the sums over antisymmetric pairs are unrestricted. We have only retained the displayed massive bi-spinor couplings, not all interactions at this mass level.

\section{Comments on the Bergman--Gaberdiel duality} 
\label{Section4}

It was conjectured in \cite{Bergman:1999km} that the 0B orientifold with 32 ${\rm D9}^- \mbox{-}{\overline{{\rm D9}^-}}$ branes  is dual to the compactified bosonic string at the $Spin(32)^2 / \mathds{Z}_2^2$ enhanced gauge symmetry point. We briefly review this duality and clarify some of its aspects.

The torus amplitude of the 0B string is given by \cite{Dixon:1986iz,Seiberg:1986by}
\begin{equation}
{\cal T} = \bigl( |O_{8}|^2 + |V_{8}|^2 + |S_{8}|^2 + 
|C_{8}|^2 \bigr) \frac{1}{|\eta^8|^2} \ . \label{dual1}        
\end{equation}
There are three distinct orientifold descendants. We are interested here in the one obtained from the standard left-right symmetry $\Omega$, for which the Klein bottle amplitudes in the loop and tree-level channels are
\begin{equation}
{\cal K} = \frac{1}{2} \left( O_{8} + V_{8} - S_{8} - 
C_{8} \right) \frac{1}{\eta^8} \quad \to \quad 
\tilde{{\cal K}} = 2^5  \frac{V_{8}}{\eta^8} \ . \label{dual2}        
\end{equation}
The closed string spectrum contains a tachyon, the metric, the dilaton and two R-R two-forms $C_2,C'_2$. As usual, one adds their magnetic duals and two non-dynamical 10-forms, and denotes the whole set by $C_2,C'_2,C_6,C'_6,C_{10},C'_{10}$. It is also convenient to define
$C_p^{\pm} \sim C_p \pm C'_p$. 
There are different sets of charged D-branes, D$p^+$ and D$p^-$, with $p=1,5,9$. The O9-plane has tension, but is not charged, and therefore there is a priori no need to add background D9-branes. If one wants to cancel the dilaton tadpole, however, one can add $n$ ${\rm D9}^+\mbox{-}{\overline{{\rm D9}^+}}$ and $32-n$ ${\rm D9}^-\mbox{-}{\overline{{\rm D9}^-}}$ pairs, resulting in a gauge group $SO(n)^2 \times SO(32{-}n)^2$. The case relevant to the duality \cite{Bergman:1999km} is $n=0$,\footnote{The case $n=32$ is equivalent.} with perturbative gauge group $SO(32)^2/\mathds{Z}_2$. The ten-dimensional open string spectrum contains, in addition to the gauge bosons, tachyons in the bi-fundamental $({\bf 32},{\bf 32})$, and no spacetime fermions. The relevant field content of the theory is displayed in Table \ref{0BOmega}. The charged D1-branes are come in  two types,   
${\rm D1}^+$ and ${\rm D1}^-$, together with the corresponding antibranes. Excluding the $\overline{{\rm D1}^{\pm}}$ antibranes for stability reasons, the spectrum of  
$d_1$ ${\rm D1}^+$ and $d_2$ ${\rm D1}^-$-branes contains $SO(d_1) \times SO(d_2)$ two-dimensional gauge bosons, eight scalars in the symmetric representations  
$(\ydiagram{2},1) + (1,\ydiagram{2})$
and eight Majorana fermions in the bi-fundamental $({\bf \Box}, {\bf \Box})$. 
For strings stretching between a D1-brane and a D9-brane, the spectrum depends on the choice of $\pm$ variants. Open strings stretched between a ${\rm D1}^{-}$-brane and the ${\rm D9}^{-}$- or $\overline{{\rm D9}^-}$-branes do not produce massless modes on the ${\rm D1}^{-}$ worldsheet: the R-R boundary state contribution vanishes, while the NS-NS contribution is massive. Putting everything together, the worldsheet theory of the ${\rm D1}^{-}$ contains only eight left- and eight right-moving scalars, parametrising the embedding of the string in ten-dimensional spacetime. Consider now the ${\rm D1}^+$ string. The open strings stretched between a ${\rm D1}^{+}$-brane and the background ${\rm D9}^{-}$- and $\overline{{\rm D9}^-}$-branes lead to massless open string states in the twisted R sector: each D9-brane contributes a single massless fermion of definite chirality, while each anti-D9-brane contributes a fermion of the opposite chirality. Altogether, the spectrum consists of eight left- and eight right-moving scalars, together with 32 left- and 32 right-moving fermions transforming in the $(\mathbf{32},\mathbf{1})$ and $(\mathbf{1},\mathbf{32})$ of $SO(32)\times SO(32)$, respectively. This precisely matches the worldsheet content of the dual bosonic string on the $T^{16}$ torus described above, in its fermionic formulation. This was the main argument for the conjectured duality \cite{Bergman:1999km}. The tachyon couplings to D-branes in type 0 strings were subsequently computed in \cite{Klebanov:1998yya,Garousi:1999fu,Garousi:2003db} and shown to match the bosonic computations, consistently with the conjectured duality \cite{Garousi:2026nvz}. 

Although the theory with $32$ ${\rm D9}^-\mbox{-}{\overline{{\rm D9}^-}}$ background branes and $SO(32)^2/ \mathds{Z}_2$ perturbative gauge group does not have spacetime fermions in its spectrum, there are chiral fermions in more general backgrounds containing arbitrary numbers of D9$^{\pm}$- and $\overline{{\rm D9}^{\pm}}$-branes. Their anomaly cancellation requires a Green--Schwarz mechanism in ten dimensions and an inflow mechanism on lower-dimensional branes. Working out the anomaly cancellation and restricting at the end to the case of interest, $n=0$ with only $32$ ${\rm D9}^-\mbox{-}{\overline{{\rm D9}^-}}$ pairs, and to the ${\rm D1}^+$-brane carrying the 32 left- and 32 right-moving fermions of the D1-D9 sector, one finds the couplings \cite{Dudas:2001wd} \footnote{The notation of \cite{Dudas:2001wd} has been adapted to our conventions, which are the same as in \cite{Baykara:2026vdc}.}
\begin{equation}
\Delta S_{\rm GS} = T_1 \int_{\rm D9} C_2^{(-)} X_8^{(-)} + T_5 \int_{\rm D9} C_6^{(+)} X_4^{(-)} +
T_1 \int_{{\rm D1}^+} C_2^{(+)} \ , \label{gs1} 
\end{equation} 
where
\begin{eqnarray}
&& X_4^{(-)} = \frac{1}{4} (\Tr F_R^2 - \Tr F_L^2) \ , \nonumber \\
&& X_8^{(-)} = \frac{1}{24} (\Tr F_L^4 - \Tr F_R^4) - \frac{\Tr R^2}{192}  (\Tr F_L^2 - \Tr F_R^2) \ , \label{gs2} 
\end{eqnarray}
and $F_{L/R}$ are the $\mathfrak{so}(32)$ field strengths associated to the background ${\rm D9}^-$ and ${\overline{{\rm D9}^-}}$ branes, respectively. One deduces the Bianchi identity for $n=0$,
\begin{equation}
d F_3^{(+)} = \frac{1}{4} \bigl(\Tr F_L^2 - \Tr F_R^2\bigr) \ , \label{gs3}    
\end{equation}
which matches its S-dual, the modified Bianchi identity \eqref{csbos} of the bosonic string, and gives additional support to the conjectured duality. 

An important test of the heterotic--type I duality was the matching of the D0-particle of type I with massive non-BPS but stable states on the heterotic side \cite{Sen:1998tt,Witten:1998cd}. The massive spectrum of the $Spin(32)/ \mathds{Z}_2$ heterotic string contains non-BPS states in the chiral spinorial representation. Although non-BPS, they are stable, since they are the lightest states in the spinorial representation of the gauge group. As such, they should be visible on the type I side as well, and they are indeed interpreted as non-BPS D0-particles. A single D0-particle, with $O(1) = \mathds{Z}_2$ Chan--Paton gauge group, has, in addition to its position, massless D0-D9 states from the Ramond sector, in the fundamental representation of the $SO(32)$ gauge group.  There are therefore 32 one-dimensional fermions $\psi_I$, satisfying a Clifford algebra $\{ \psi_I, \psi_J\} = \delta_{IJ}$. To construct the corresponding Fock space, one defines $16$ creation and $16$ annihilation operators satisfying the fermionic harmonic oscillator algebra. The $O(1)$ gauge symmetry requires the gauge-invariant states to involve an even number of fermionic oscillators, and one gets the chiral spinor representation of $Spin(32)/ \mathds{Z}_2$, in agreement with the non-BPS spinorial states on the heterotic side.     

\vskip 5mm

In the Bergman--Gaberdiel duality, despite the absence of supersymmetry, there is a similar story \cite{Michishita:1999it,Fraiman:2026ltu}. The massive bi-spinor states $|S_{32}|^2$, $|C_{32}|^2$ of the bosonic string at the $Spin(32)^2/ \mathds{Z}_2^2$ enhanced symmetry point are stable, being the lightest states carrying spinorial quantum numbers of the gauge group. On the 0B$/\Omega$ orientifold side with gauge group $SO(32)^2$, there are two types of uncharged ${\rm D0}^{\pm}$-branes, differing in their coupling to the closed string singlet tachyon. For $(d_+,d_-)$ such branes, the Chan--Paton factors lead to a gauge group $O(d_+) \times O(d_-)$,  tachyons in the adjoint $(\vcenter{\hbox{\ydiagram{1,1}}},1) + (1,\vcenter{\hbox{\ydiagram{1,1}}})$, nine scalars in the symmetric representation $(\ydiagram{2},1)+(1,\ydiagram{2})$ and $32$ one-dimensional fermions in the bi-fundamental $(\Box,\Box)$. The ${\rm D0}^-$-D9 sector is massive, whereas the ${\rm D0}^+$-D9 sector contains 32+32 fermions in the $(\Box,1)+ (1,\Box)$. The stable D-particles are the D0-branes with 
$(d_+,d_-)=(1,0),(0,1),(1,1)$.

The ${\rm D0}^+$-particle, i.e. $(1,0)$, can be identified with the bosonic string scalar in the $({\bf s},{\bf s})\oplus ({\bf c},{\bf c})$ of $Spin(32)^2/ \mathds{Z}_2^2$ \cite{Michishita:1999it,Fraiman:2026ltu}. The nine bosons are the transverse coordinates of the ${\rm D0}^+$-brane, while the quantisation of the massless fermions gives a bi-spinor of $Spin(32)^2/ \mathds{Z}_2^2$, and the $O(1)$ gauge symmetry constrains the total number of fermionic oscillators to be even, leaving the chiral--chiral and antichiral--antichiral representations. This determines the global gauge group of the type 0B orientifold theory as $Spin(32)^2/ \mathds{Z}_2^2$ instead of the perturbative $SO(32)^2 / \mathds{Z}_2$ \cite{Fraiman:2026ltu}.

Following \cite{Witten:1998cd,David:2001nq}, one expects instead the ${\rm D0}^-$-particle, i.e. $(0,1)$, to be an instanton particle, and the combined $(1,1)$ D0-brane to be a bound state of the scalar in $({\bf s},{\bf s})\oplus ({\bf c},{\bf c})$ with the instanton particle. The ${\rm D0}^-$-particle only carries the nine transverse scalars and is a singlet scalar particle in ten dimensions. This is compatible with the instanton particle because there are no massless fermions in the theory, hence no fermionic zero modes \cite{Witten:1998cd}. For the bound state, the two fermions in the spinor representation of $Spin(9)$ combine into a complex fermion $\psi_a$ satisfying $\{ \psi_a, \bar \psi_b\} = 2 \delta_{ab}$. The $O(1)\times O(1)$ gauge symmetry requires even numbers of both kinds of oscillators, giving the bound state in the $Spin(9)$ representation $\bigoplus_{k=0}^{8} \wedge^{2k} {\bf s}_9 = ({\bf 44}\oplus {\bf 84})\otimes({\bf 44}\oplus {\bf 84}) \oplus {\bf 128}\otimes {\bf 128}$ times the $Spin(32)^2/ \mathds{Z}_2^2$ representation $({\bf s},{\bf s})\oplus ({\bf c},{\bf c})$. Note that, contrary to the expectation of \cite{David:2001nq}, one only gets bosons.

There is no regular instanton solution, and the singularity at the centre must be resolved in string theory \cite{Witten:1998cd}. We only have the topological information that $\pi_8\bigl( Spin(32)^2/ \mathds{Z}_2^2\bigr) = \mathds{Z}_2\times \mathds{Z}_2$, and the analysis of the D0-branes in the 0B orientifold. There the two gauge bundles $E$ and $F$ are carried by the ${\rm D9}^-$ and anti-${\rm D9}^-$-branes, and only the class $[E]-[F]$ is conserved in K-theory \cite{Witten:1998cd}. The instantons of the two factors therefore carry the same $\mathds{Z}_2$ charge, that of the ${\rm D0}^-$-brane, and the diagonal instanton is trivial. We assume the same in the bosonic string and take the instanton in one $SO(32)$ factor, the other gauge field and the tachyon vanishing. The effective theory is not reliable at the core, because the instanton shrinks to string size. Away from it the gauge field is pure gauge in the non-trivial class, and its $Spin(9)$-covariant form is
\be A(x) = f(|x|) U^{-1} d U \; , \ee
with $f(\infty) = 1$ and
\be U = \upsilon^{-1} \left(  \begin{array}{cc} \frac{x^i}{|x|}   \gamma_i  & 0 \\ 0 & \mathds{1}_{16} \end{array}\right) \upsilon \; , \ee
where $\gamma_i$ are the symmetric $16\times 16$ gamma matrices of $Spin(9)$ and $\upsilon$ is a constant $SO(32)$ rotation. Constant gauge rotations are global symmetries, so $\upsilon$, identified up to the left action of the stabiliser $H=\mathds{Z}_2\times SO(16)'$, defines the rigid rotor coordinates of the instanton particle, as in \cite{Adkins:1983ya,Nelson:1983fn}. Here $SO(16)'$ rotates the lower block and $\mathds{Z}_2$ is generated by ${\rm diag}(-\mathds{1}_{16},\mathds{1}_{16})$. In this gauge the winding is at infinity. The gauge transformation by $U$, singular at the centre only, gives $A = (1-f(|x|))\, U^{-1}d U $, which vanishes at infinity, 
as for the four-dimensional Yang--Mills instanton in the singular gauge \cite{Belavin:1975fg,tHooft:1976snw}. The same $\mathds{Z}_2$ class is then carried by the transition function on a sphere surrounding the core. Global charges and the partial waves of the particle are defined in this second gauge, which we use below. By the Peter--Weyl theorem, $L^2(H \backslash SO(32))$ is spanned by the matrix elements of the irreducible representations of $SO(32)$, with the first index restricted to $H$-invariants,
\be L^2\bigl(H \backslash SO(32) \bigr) \cong  \bigoplus_{\lambda}R_\lambda^{H} \otimes R_\lambda\; . \ee
Gauge transformations act on $R_\lambda$, and spatial rotations act on $R_\lambda^{H}$ through $Spin(9)\subset SO(16)$, the upper block. The tensor product with the Hilbert space of the particle in $({\bf s},{\bf s})$ decomposes accordingly as
\be L^2\bigl(H \backslash SO(32) \bigr) \otimes L^2(\mathds{R}^9) \otimes ({\bf s},{\bf s}) \cong  \bigoplus_{\lambda}R_\lambda^{H} \otimes L^2(\mathds{R}^9)  \otimes (R_\lambda\otimes {\bf s}) \otimes {\bf s} \; . \ee
The D0-brane bound state is in $({\bf  s},{\bf  s})$, and ${\bf s}\subset R_\lambda\otimes {\bf s}$ if and only if $R_\lambda \subset {\bf s}\otimes {\bf s}=\bigoplus_{k=0}^7 \Lambda^{2k} \oplus \Lambda^{16}_+ $, with multiplicity one. For the particle in $({\bf c},{\bf c})$ one gets $R_\lambda \subset {\bf c}\otimes {\bf c}=\bigoplus_{k=0}^7 \Lambda^{2k} \oplus \Lambda^{16}_- $. In both cases the $H$-invariants give the spins in the representation $ \bigoplus_{k=0}^8 \wedge^{2k}  {\bf s}_9 $, matching the representation content of the D0-brane of type $(1,1)$. This assumes that the particle is bound in an $s$-wave independently of its gauge index, so that the spin is carried by the rotor only. This is the case wherever the Yang--Mills field strength vanishes, i.e. where $f(|x|)=1$. At the core it is an assumption on the string resolution. Other total charges also occur in the rotor spectrum and are disregarded here, because the state identified with the D0-brane of type $(1,1)$ must carry the same $Spin(32)^2/ \mathds{Z}_2^2$ charge.  Projecting the product of the rotor state in $\Lambda^{2k}$ and the particle state $\psi^{\beta\bar\alpha}(x)$ onto the total charge $({\bf s},{\bf s})$, the bound state with spin indices $a_1\dots a_{2k}$ reads
\be   \Psi^{\alpha\bar\alpha}_{a_1\dots a_{2k}}(\upsilon,x) =   \Gamma^{I_1\dots I_{2k}\,\alpha}{}_{\beta}\, \upsilon_{a_1 I_1} \dots \upsilon_{a_{2k}I_{2k}} \,  \psi^{\beta\bar \alpha}(x) \; , \ee
where $(\beta,\bar\alpha)$ are the gauge indices of the particle, $(\alpha,\bar\alpha)$ those of the bound state, $I_i$ are $SO(32)$ vector indices, and the $a_i=1,\dots,16$ label the rows of $\upsilon$ in the upper block, which transform in the spinor representation of $Spin(9)$ and carry the spin. In the analysis above, we assumed that the ground state of the particle in the instanton background is spherically symmetric, $\psi^{\beta\bar \alpha}(x)  = u(|x|) T^{\beta \bar \alpha}$, with the same $u$ for an arbitrary constant tensor $T^{\beta \bar \alpha}$. This reproduces the spins of the D0 bound state of type $(1,1)$, which are degenerate at tree level. One expects this degeneracy to be lifted by higher-order corrections. In the rotor description the energy depends on the representation $\Lambda^{2k}$ of the rotor and the spin, and a proper bound state analysis would require the string resolution of the core. We stress that this only matches the quantum numbers of coincident branes: neither side of the duality gives evidence that the two particles actually bind.

\begin{table}[t]
\centering
\renewcommand{\arraystretch}{1.6}
\begin{tabular}{l c c c}
\toprule
State & Gauge representation & Sector & $M^2$ \\
\midrule
Tachyon $T$ & $(\mathbf{1},\mathbf{1})$ & closed $O_8$ & $-\frac{2}{\alpha'}$ \\
Tachyons $V$ & $\left(\,\ydiagram{1}\,,\,\ydiagram{1}\,\right)$ & open ${\rm D9}^--\overline{{\rm D9}^-}$ & $-\frac{1}{2\alpha'}$ \\
Gauge bosons $A_{\mu\,L,R}$ & $\left(\,\ydiagram{1,1}\,,\mathbf{1}\right)\oplus \left(\mathbf{1},\,\ydiagram{1,1}\,\right)$ & open ${\rm D9}^--{\rm D9}^-$ and $\overline{{\rm D9}^-}-\overline{{\rm D9}^-}$ & $0$ \\
$g_{\mu\nu},\ \varphi$ & $(\mathbf{1},\mathbf{1})$ & closed $V_8$ & $0$ \\
$C_{\mu\nu}^{\pm}$ & $(\mathbf{1},\mathbf{1})$ & closed $S_8$, $C_8$ & $0$ \\
Bi-spinors $S,C$ & $( {\bf s} , {\bf s}) \oplus ( {\bf c} , {\bf c}) $  & D0$^+$-particle & $ \bigl(\frac{T_0}{g_s}\bigr)^2$ \\
\bottomrule
\end{tabular}
\caption{Type 0B/$\Omega$ string spectrum with 32 ${\rm D9}^--\overline{{\rm D9}^-}$ branes.}
\label{0BOmega}
\end{table}

\vskip 5mm

Some further arguments, puzzles and their potential solutions for this duality were recently discussed in \cite{Baykara:2026vdc}. One issue discussed there is that the D1$^-$-brane should become infinitely heavy and decouple, since there is no two-form for it to couple to on the bosonic side. It was argued that this can be realised by tachyon condensation in the orientifold. Another issue is that the bi-adjoint Narain moduli $\Phi$  on the bosonic side are unmatched on the orientifold side. It was argued there that they acquire masses at one loop. The perturbative computation gives a tachyonic mass squared, and it was conjectured that the sign changes at strong coupling, so that the Narain moduli become massive.

A natural question is whether the Bergman--Gaberdiel duality can be generalised beyond the case of the $SO(32)$ enhanced symmetry point. An obvious generalisation is to take an arbitrary number $n$ of ${\rm D9}^-\mbox{-}{\overline{{\rm D9}^-}}$ pairs on the 0B orientifold side. In this case, one generates a dilaton tadpole, but there are still no spacetime fermions in the D9-brane spectrum. The D1$^+$-string then has central charge $c_L=c_R= 8 + n/2$. If $n > 32$, one finds a supercritical bosonic string with a time-dependent linear dilaton profile, whereas for $n < 32$, one finds a subcritical string with a space-dependent linear dilaton. The sign of the scalar potential for the dilaton that is generated matches the sign of the dilaton tadpole on the orientifold side.  It was noticed in  \cite{Baykara:2026vdc}
that the subcritical case can also be obtained by annihilating some (say $m$) of the brane-antibrane D9 pairs on the orientifold side, leading to a gauge group $SO(32{-}m)^2$.  On the bosonic side, this corresponds to a vacuum expectation value of the tachyon in the bi-fundamental representation of the gauge group, which on the worldsheet gives masses to $m$ pairs of left- and right-moving fermions.

\section{Orientifolds of the bosonic string at the \texorpdfstring{$Spin(32)^2/ \mathds{Z}_2^2$}{Spin(32)2/Z22}  enhancement point} 
\label{Section5}
There are four inequivalent orientifolds of the bosonic string at the $Spin(32)^2/ \mathds{Z}_2^2$ enhancement point, where $\mathds{Z}_2^2$ is the diagonal centre. The first three orientifold involutions combine the worldsheet parity $\Omega$, acting on the states of \eqref{bos2}, with an element of the centre $\mathds{Z}_2 \times \mathds{Z}'_2$ of the $Spin(32)^2/ \mathds{Z}_2^2$ gauge group, which acts on the four characters as
\begin{eqnarray}
&  \qquad \qquad &O_{32} \quad V_{32} \quad S_{32} \quad C_{32} \  \nonumber \\
 & \mathds{Z}_2 \ &1 \qquad 1 \quad -1 \quad -1 \ \nonumber \\
  & \mathds{Z}'_2 \ &1 \quad -1 \qquad 1 \quad -1 \ . \label{ori1}
\end{eqnarray} 
Using that 
\begin{equation}
e^{2 i \pi (P_L+P_R, \lambda_i)} = 1 
\  \label{ori4} 
\end{equation}
for $\lambda_i \in \{ 0,v,s,c\}$ and for all states of the theory, one can identify 
\begin{equation}
\mathds{Z}_2 \quad : \quad \delta_v =e^{2\pi i  (v,P_L )}= e^{\pi i  (v,P )} \quad , \quad 
\mathds{Z}'_2 \quad : \quad \delta_s=e^{2\pi i  (s,P_L )}  = e^{\pi i (s,P)} \ , \label{ori2}
\end{equation}
such that the orientifold involution 
\begin{equation}
\Omega_i = \Omega \ \delta_i^L  \equiv
\Omega \ \delta_i^{\frac12}
\ , \label{ori3}   
\end{equation}
gives a phase reminiscent of a half-shift on the compactification torus. However, the compactification is non-geometric and $p_L+p_R$ cannot be interpreted as the momentum, since it depends on the winding $p_L-p_R\in D_{16}$ through the $B$ field.

We now construct explicitly the four distinct orientifold models of the bosonic string at the $Spin(32)^2/ \mathds{Z}_2^2$ enhancement point. 
The first orientifold model is obtained by using the usual left-right interchange $\Omega$. The Klein bottle amplitude is 
\begin{eqnarray}
&& {\cal K}_1 = \frac{1}{2} \frac{O_{32} + V_{32} + S_{32}+ C_{32}}{\eta^8} \ , \nonumber \\
&& \tilde{{\cal K}}_1 = 2^5 \frac{O_{32}}{\eta^8}  
\ . \label{ori5} 
\end{eqnarray}
The closed string gauge group is broken by $\Omega$ to $G_c = SO(32)/ \mathds{Z}_2$ and the closed string spectrum is displayed in Table \ref{bosOmega}. We denote by $\Lambda^{p,p}$ the irreducible representation of $SO(32)$ of highest weight $2\sum_{i=1}^p e_i$, where the $e_i$ are the orthonormal weights of the vector representation. It is the traceless tensor with the symmetry of the Young diagram with two columns of height $p$. For example, $\Lambda^{1,1}$ is the symmetric traceless tensor and $\Lambda^{2,2}$ has the symmetries of the Weyl tensor.

\begin{table}[t]
\centering
\renewcommand{\arraystretch}{1.6}
\begin{tabular}{l c c c}
\toprule
State & Gauge representation & $(p_L^2,p_R^2,N_L,N_R)$ & $M^2$ \\
\midrule
Tachyon $T$ & $\mathbf{1}$ & $(0,0,0,0)$ & $-\frac{4}{\alpha'}$ \\
Tachyons $V$ & $\ydiagram{2} \cong {\bf 1} \oplus \Lambda^{1,1}$ & $(1,1,0,0)$ & $-\frac{2}{\alpha'}$ \\
Gauge bosons $A_{\mu}$ & $\ydiagram{1,1} \cong \Lambda^2$ & $(2,0,0,1)$ and $(0,2,1,0)$ & $0$ \\
$g_{\mu\nu}, \ \varphi$ & $\mathbf{1}$ & $(0,0,1,1)$ & $0$ \\
Narain moduli $\Phi $ & $\ydiagram{2,2} \oplus \ydiagram{1,1,1,1}\cong {\bf 1} \oplus \Lambda^{1,1} \oplus \Lambda^{2,2} \oplus \Lambda^4$ & $(2,2,0,0)$ & $0$ \\
Massive $4n$-forms & $ \bigoplus_{n=0}^8 \Lambda^{4n}$  & $ (4,4,0,0)$ & $ \frac{4}{\alpha'}$ \\
\bottomrule
\end{tabular}
\caption{Closed string spectrum for the bosonic string orientifold at the $Spin(32)^2/ \mathds{Z}^2_2$ enhanced point.}
\label{bosOmega}
\end{table}

The second orientifold is constructed starting from the projection $\Omega \delta^L_v$.  The Klein bottle amplitude is
\begin{eqnarray}
&& {\cal K}_2 = \frac{1}{2} \frac{O_{32} + V_{32} - S_{32} - C_{32}}{\eta^8} \ , \nonumber \\
&& \tilde{{\cal K}}_2 = 2^5 \frac{V_{32}}{\eta^8}  
\ . \label{ori9} 
\end{eqnarray}
The closed string gauge group is also broken to $G_c = SO(32)/\mathds{Z}_2$. The tachyonic and massless closed string spectrum is identical to that of the previous case, but the lowest mass states in the spinor sector are now in $\bigoplus_{n=0}^7 \Lambda^{4n+2}$.

The third orientifold is constructed starting from the projection $\Omega \delta^L_s$.  The Klein bottle amplitude is
\begin{eqnarray}
&& {\cal K}_3 = \frac{1}{2} \frac{O_{32} - V_{32} + S_{32} - C_{32}}{\eta^8} \ , \nonumber \\
&& \tilde{{\cal K}}_3 = 2^5 \frac{S_{32}}{\eta^8}  
\ . \label{ori13} 
\end{eqnarray}
The closed string gauge group is again broken to $G_c = SO(32)/ \mathds{Z}_2$, the tachyonic states $V$ are now in the antisymmetric representation of $SO(32)$, and the lowest mass states in the spinor sector transform in $\bigoplus_{n=0}^7 \Lambda^{2n} \oplus \Lambda^{16}_+$. 

The fourth orientifold is $\Omega T_o$ with $T_o$ the T-duality realising the outer automorphism of $D_{16}$, so that it is an orientifold by $\Omega$ of the theory with partition function \eqref{bos5}. The corresponding Klein bottle amplitude is
\begin{equation}
{\cal K}_4 = \frac{1}{2} (O_{32}+V_{32}) \frac{1}{\eta^8}  \quad \to 
\quad \tilde{{\cal K}}_4 = \frac{2^5}{2} (O_{32}+V_{32}) \frac{1}{\eta^8} \  \label{ori14}  
\end{equation}
and one gets again a tachyonic and massless closed string spectrum identical to the one displayed in Table \ref{bosOmega}, while the stable particles of lowest mass in the spinor sector are now in $\bigoplus_{n=0}^7 \Lambda^{2n+1} $. 

\vskip 5mm

The three orientifolds \eqref{ori5}, \eqref{ori9} and \eqref{ori14} have the same tachyonic and massless spectrum, but differ in their spectrum in the bi-spinor sector. As we will see in the following,  they are all compatible with the perturbative spectrum of the 0A orientifold with 32 ${\rm D9}^-$-branes, but the identification of the stable ${\rm D0}^+$-branes will rule out
  \eqref{ori9} and \eqref{ori14}, distinguishing \eqref{ori5} as the unique candidate for the conjecture.

For completeness, we also give the orientifold of the other bosonic string, with gauge group $(Spin(32)/ \mathds{Z}_2)^2$ and partition function \eqref{bos6}, whose Klein bottle amplitude is
\begin{equation}
{\cal K} = \frac{1}{2} (O_{32}+S_{32}) \frac{1}{\eta^8}  \quad \to 
\quad \tilde{{\cal K}} = \frac{2^5}{2} (O_{32}+S_{32}) \frac{1}{\eta^8}  \ . \label{ori15}  
\end{equation}

\section{The type 0A -- bosonic string orientifold duality}
\label{Section6}

The type 0A string is defined by the torus amplitude 
\begin{equation}
{\cal T} = \left( |O_8|^2+ |V_8|^2 + S_8 {\bar C}_8 +  C_8 {\bar S}_8 \right) \frac{1}{|\eta^8|^2} \ , \label{0a1}   
\end{equation}
which, unlike the IIA parent theory, is left-right symmetric. The 0A$/\Omega$ orientifold is constructed from the Klein bottle
\begin{equation}
{\cal K} = \frac{1}{2} (O_8+V_8)   \frac{1}{\eta^8}  \quad \to \quad 
\tilde{{\cal K}} = \frac{2^5}{2} (O_8+V_8)  \frac{1}{\eta^8}   \ . \label{0a2} 
\end{equation}
The orientifold projection retains one linear combination of the R-R forms of rank $1$ and $3$ and of their duals of rank $5$ and $7$. The O9-plane is uncharged and therefore does not require background D9-branes for consistency. However, if one wants to cancel the dilaton (and possibly the tachyon) tadpole, one can add uncharged D9-branes, with gauge group $SO(n_1) \times SO(n_2)$ and the open string one-loop amplitudes 
\begin{eqnarray}
&& {\cal A}_{99} =  \left\{ \frac{n_1^2 + n_2^2}{2} (O_8+V_8) - n_1 n_2 (S_8+C_8)   \right\}   \frac{1}{\eta^8} \ , \nonumber \\
&& {\cal M}_9 =   \left\{  - \frac{n_1 + n_2}{2} {\hat V}_8 + \frac{n_1 - n_2}{2} {\hat O}_8  \right\}   \frac{1}{{\hat \eta}^8} 
\ . \label{0a3} 
\end{eqnarray}
From the tree-level channel amplitudes
\begin{eqnarray}
&& \tilde{{\cal A}}_{99} = \frac{2^{-5}}{2} \left[ (n_1 + n_2)^2 V_8 + 
(n_1 - n_2)^2 O_8 \right]  \frac{1}{\eta^8} \ \ , \nonumber \\
&& \tilde{{\cal M}}_9 = \left\{    - (n_1 - n_2) {\hat O}_8 - (n_1 + n_2) {\hat V}_8  \right\}   \frac{1}{{\hat \eta}^8} 
\  \label{0a4} 
\end{eqnarray}
one finds the tadpole conditions
\begin{equation}
n_1 + n_2 = 32 \quad {\rm (dilaton)} \quad , \quad  n_1 - n_2 = 32 \quad {\rm (tachyon)} \ .  \label{0a5}    
\end{equation}
There is a distinguished model based on the $SO(32)$ gauge group with $n_1=32,n_2=0$, which cancels both tadpoles. This is the model conjectured in \cite{Dudas:2001wd} to be dual to an orientifold of the bosonic string. The main argument put forward in \cite{Dudas:2001wd} is the spectrum of the D1-branes, with further arguments provided in \cite{Baykara:2026vdc}.\footnote{In particular, \cite{Baykara:2026vdc} proposed a potential solution to the remaining puzzles, namely the absence of the R-R forms of the 0A orientifold on the bosonic side and the absence of the Narain moduli of the bosonic orientifold on the 0A orientifold side. In what follows we add a result potentially relevant to the second puzzle, by showing that these states receive a mass correction at the crosscap level.}  We will call these $n_1$ D9-branes ${\rm D9}^-$-branes, following the conventions in
\cite{Baykara:2026vdc}.\footnote{This terminology assumes that the O9-plane of the model has negative tension and positive coupling to the closed-string tachyon. } 
For the uncharged D$p$-branes with odd $p$, the amplitudes after the orientifold projection are given by\footnote{For notational simplicity, we do not write explicitly the contribution of the spacetime bosons to the string amplitudes of the probe branes. Each NN bosonic coordinate contributes $1/\eta$ as before ($1/\hat\eta$ in the M\"obius), as does each DD bosonic coordinate in the cylinder. Each ND bosonic coordinate in the cylinder contributes instead a factor $\sqrt{\eta/\vartheta_4}$, while each DD bosonic coordinate in the M\"obius of a D$p$-brane contributes a factor $\sqrt{2 {\hat \eta} / {\hat \vartheta}_2}$.} 
\begin{eqnarray}
&& {\cal A}_{pp} \sim \frac{d_1^2+ d_2^2}{2}  (O_{p{-}1} + V_{p{-}1})( O_{9{-}p} +V_{9{-}p}) -  d_1 d_2  (S_{p{-}1}+ C_{p{-}1})(S_{9{-}p} + C_{9{-}p}) \ , \label{ampdms3} \\
&& {\cal M}_{p} \sim   \frac{d_1 - d_2}{2} ({\hat O}_{p{-}1} {\hat O}_{9{-}p}+ {\hat V}_{p{-}1} {\hat V}_{9{-}p}) +    \frac{d_1 + d_2}{2} ({\hat O}_{p{-}1} {\hat V}_{9{-}p}- {\hat V}_{p{-}1} {\hat O}_{9{-}p})   \ , \nonumber \\
&& {\cal A}_{p9} \sim \left(n_1 d_1 + n_2 d_2 \right) (O_{p{-}1}+V_{p{-}1}) (S_{9{-}p}+C_{9{-}p})- \left(n_1 d_2 + n_2 d_1 \right)  (S_{p{-}1}+ C_{p{-}1}) 
(O_{9{-}p}+V_{9{-}p}) \ .  \nonumber
\end{eqnarray}
The Chan--Paton gauge group of the D1-branes is $O(d_1) \times O(d_2)$, and the only tachyon-free configuration is $(d_1,d_2)=(0,1)$. The corresponding D1$^+$-brane has eight transverse scalar fields. The D1$^+$-D9$^-$ sector has $n_1$ massless Majorana two-dimensional fermions including both chiralities. For the particular
case $n_1=32$ we obtain the degrees of freedom of the critical bosonic string at the $Spin(32)^2/\mathds{Z}_2^2$  enhanced symmetry point.\footnote{Note that if one ignores the tachyon tadpole in ten dimensions, one could also take $(n_1,n_2)=(0,32)$, i.e. background D9$^+$-branes instead of D9$^-$-branes. In this case, however, the D0-D9 fermions come from the D0$^-$-brane, charged under the R-R 1-form, which is missing on the bosonic side.  This gives a further justification for the background configuration $(n_1,n_2)=(32,0)$, which cancels both the dilaton and the tachyon tadpoles.  } However, the D1$^+$-brane only carries a $\mathds{Z}_2$ charge, and the identification of the left and right $SO(32)$ gauge groups suggests that parity is a gauge symmetry of its worldvolume theory, consistently with its conjectured bosonic dual. 

This matching with the bosonic orientifold at the $Spin(32)^2/\mathds{Z}_2^2$ enhancement point led to the duality conjectured in \cite{Dudas:2001wd}. At this perturbative level, the duality would be compatible with any of the three orientifolds \eqref{ori5}, \eqref{ori9} and \eqref{ori14} of the bosonic string. We shall now see that the D0-brane singles out the usual orientifold projection \eqref{ori5}.

As in the type I--heterotic duality and in the Bergman--Gaberdiel duality, we now look for the duals of the stable massive states of the bosonic string orientifold. Before the orientifold projection, the type 0A string theory has two different types of charged D$p$-branes for even $p$ and uncharged branes for odd $p$. 
The string amplitudes for charged D-branes are given by
\begin{eqnarray}
 {\cal A}_{pp} &\sim& (d_1 {\overline d_1}+ d_2 {\overline d_2}) (V_{p{-}1} O_{9{-}p}+ O_{p{-}1} V_{9{-}p}) -  ( d_1 {\overline d_2}+ {\overline d_1} d_2 ) S'_{p{-}1} S'_{9{-}p}  \ , \nonumber \\
 \tilde{{\cal A}}_{pp} &\sim& \frac{2^{- \frac{p+1}{2}}}{2} \Bigl\{ |d_1 + d_2|^2 \bigl(V_{p{-}1} O_{9{-}p}+ O_{p{-}1} V_{9{-}p}- S_{p{-}1} S_{9{-}p}- C_{p{-}1} C_{9{-}p}\bigr)  \nonumber \\
&& \qquad\qquad + |d_1 - d_2|^2 \bigl(O_{p{-}1} O_{9{-}p}+ V_{p{-}1} V_{9{-}p}- S_{p{-}1} C_{9{-}p}- C_{p{-}1} S_{9{-}p}\bigr) \Bigr\}  \ , \label{ampdms1} 
\end{eqnarray}
where $S_p'$ are the non-chiral characters defined in \cite{Dudas:2001wd}. 
Since the orientifold projection exchanges the two R-R forms of the type 0A theory, only one linear combination is invariant, whereas the orthogonal combination is projected out in the orientifold. As a consequence, in the orientifold, D$p$-branes with even $p$ are of two types \cite{Dudas:2001wd}. One is charged, with an orthogonal gauge group, and the other is uncharged, with a unitary gauge group. The corresponding loop amplitudes are
\begin{eqnarray}
 {\cal A}_{pp} &\sim& \Bigl(\frac{d^2}{2}+ m {\bar m}\Bigr) (V_{p{-}1} O_{9{-}p}{+} O_{p{-}1} V_{9{-}p}) + \frac{m^2{+}{\bar m}^2}{2} (O_{p{-}1} O_{9{-}p}{+} V_{p{-}1} V_{9{-}p}) -  d (m {+} {\bar m}) S'_{p{-}1} S'_{9{-}p}  \, , \nonumber \\
{{\cal M}}_{p} &\sim&  \frac{d}{2}
({\hat O}_{p{-}1} {\hat V}_{9{-}p}- {\hat V}_{p{-}1} {\hat O}_{9{-}p}) - 
\frac{m + {\bar m}}{2}
({\hat O}_{p{-}1} {\hat O}_{9{-}p}+ {\hat V}_{p{-}1} {\hat V}_{9{-}p})
\; , \nonumber \\
{\cal A}_{p9} &\sim& \left[n_1 d + n_2 (m + {\bar m}) \right] (O_{p{-}1}+V_{p{-}1}) S'_{9{-}p} - \left[n_2 d + n_1 (m + {\bar m}) \right]  S'_{p{-}1} (O_{9{-}p}+V_{9{-}p}) \; .  
\label{ampdms2} 
\end{eqnarray}
The Chan--Paton factors therefore give the gauge group $G_{{\rm D}p}= O(d) \times U(m)$.  
For the D0$^-$-brane, charged under the R-R 1-form, any number $d$ of them is stable, and the corresponding Chan--Paton gauge group is $O(d)$. Since this brane is charged under a field which is not present in the dual bosonic theory, the corresponding particles should be non-perturbative or Higgsed in the bosonic theory. Moreover, there is no tachyon in the D0$^-$-D1$^+$ sector, which suggests, by analogy with the type I--heterotic duality, that there is no mechanism for the D0$^-$-particle to dissolve in the critical D1$^+$-brane and be realised perturbatively in bosonic string theory \cite{Sen:1998ki}.

The  D0$^+$-brane is uncharged, and for a number $m$ of them the Chan--Paton gauge group is $U(m)$. There is a tachyon in the D0$^+$-D1$^+$ sector, suggesting that the  D0$^+$-particle should be perturbative in the bosonic string theory. Only one such brane ($m=1$) is stable, whereas there is a tachyon in the complex antisymmetric representation for $m\ge 2$. 
In what follows we therefore consider the case $(d,m)=(0,1)$, with gauge group $U(1)$.  
The D0$^+$-D0$^+$ sector contains the positions of the D0$^+$-particle, but no fermions. The D0$^+$-D9$^-$ sector contains $32$ one-dimensional massless fermions of charge  $1$ and  $32$ one-dimensional massless fermions of charge  $-1$, coming from the Ramond sector.\footnote{The D0 amplitudes written in \cite{Dudas:2001wd} contain typos, which were also noticed in \cite{Larotonda:2026jfj}, which appeared while we were writing this paper.} Quantisation of these states requires introducing  $32$ creation (annihilation) operators $b_I^{\dagger}$ ($b^I$) of charge $1$ ($-1$), transforming in the vector representation of $SO(32)$ and satisfying the fermionic oscillator algebra $\{ b^I , b_J^{\dagger}  \} = \delta_J^I$.  The charge operator of these fermionic oscillators is \cite{Larotonda:2026jfj}
\begin{equation}
Q = \frac{1}{2} \sum_{I=1}^{32} [ b_I^{\dagger} , b^I ]  =  \ 
\sum_{I=1}^{32} b_I^{\dagger}  b^I - 16 \ .  \label{dms3} 
\end{equation}
Since this is crucial for the duality, let us explain why the charge operator must be odd under charge conjugation, which is a symmetry of the theory realised as $(-1)^{F_L}$ in the 0A orientifold. In Appendix \ref{CCsym0A} we determine the action of $(-1)^{F_L}$ on the various fields of the theory and show that it acts on the D0$^+$-brane fields as charge conjugation, 
\be (-1)^{F_L} A_0 (-1)^{F_L}  = - A_0 \; ,\quad (-1)^{F_L} b^I (-1)^{F_L}  = b_I^\dagger \; ,\quad (-1)^{F_L} b_I^\dagger (-1)^{F_L}  = b^I\; ,  \ee
which fixes the charge operator, satisfying $Q = - (-1)^{F_L} Q (-1)^{F_L}$, to be \eqref{dms3}.

A general state in the Fock space has the form and charge
\begin{equation}
| n \rangle = \frac{1}{n !} b_{I_1}^{\dagger} \cdots b_{I_n}^{\dagger}
| 0 \rangle  \ , \ Q_n = n - 16 \ , \label{dms4} 
\end{equation}
where $| 0 \rangle$ is the ground state of charge $-16$, annihilated by all annihilation operators. The gauge-invariant states must have charge $Q_n= 0$. It follows that the D0$^+$-particle transforms in the (16-form) $\Lambda^{16}$ representation of $SO(32)$. The symmetry $ (-1)^{F_L} $ maps $|0\rangle$ to $\prod_{I=1}^{32} b_I^\dagger |0\rangle$ and acts as $\star_{32}$
\be (-1)^{F_L}\, b_{I_1}^{\dagger} \cdots b_{I_{16}}^{\dagger} | 0 \rangle
= \frac{1}{16!}\, \varepsilon_{I_1\dots I_{16}}{}^{J_1\dots J_{16}}\,
b_{J_1}^{\dagger} \cdots b_{J_{16}}^{\dagger} | 0 \rangle \ee
on $\Lambda^{16}$, splitting the representation into self-dual and anti-self-dual components $\Lambda_+^{16}\oplus  \Lambda_-^{16}$. 

This singles out the bosonic orientifold \eqref{ori5} as the unique consistent candidate for the conjectured duality. As shown in Table \ref{0Aorie}, the 0A orientifold spectrum is compatible with the bosonic theory, with the $\mathds{Z}'_2$ symmetry $\delta_s$ identified with $(-1)^{F_L}$ and the $\mathds{Z}_2$ symmetry $\delta_v$ identified with the D0$^+$-brane $\mathds{Z}_2$ K-theory charge. 
\begin{table}[t]
\centering
\renewcommand{\arraystretch}{1.6}
\begin{tabular}{l c c ccc}
\toprule
State & Gauge representation & Sector  & $M^2$ & $(-1)^{F_L}$ & $(-1)^{N_{\scalebox{0.5}{${\rm D0}^+$}}}$  \\
\midrule
Tachyon $T$ & $\mathbf{1}$ & closed $O_8$ & $-\frac{2}{\alpha'}$ & $1$& $1$ \\
Tachyons $V$ & $\ydiagram{2} \cong {\bf 1} \oplus \Lambda^{1,1}$ & open $O_8$ & $-\frac{1}{2\alpha'}$ & $ -1$& $1$\\
Gauge bosons $A_{\mu}$ & $\ydiagram{1,1} \cong \Lambda^2$ & open $V_8$ & $0$ & $ 1$& $1$\\
$g_{\mu\nu}, \ \varphi$ & $\mathbf{1}$ & closed $V_8$ & $0$ & $ 1$& $1$\\
$C_\mu$, $C_{\mu\nu\rho}$  & $\mathbf{1}$ & closed $ S_8,C_8$ & $0$ & $ -1$& $1$\\
Massive $16$-form & $  \Lambda^{16}$  & D0-brane particle & $ \bigl(\frac{T_0}{g_s}\bigr)^2$ & $ \star_{32} $ & $-1$\\
\bottomrule
\end{tabular}
\caption{Type 0A$/\Omega$ string orientifold with 32 ${\rm D9}^-$-branes.}
\label{0Aorie}
\end{table}
We find in particular that only the states in the irreducible representations  $\Lambda^{16}_+\subset {\rm Sym}^2 {\bf s}$ and $\Lambda^{16}_-\subset {\rm Sym}^2 {\bf c}$ are  stable in the 0A orientifold.\footnote{The D0-brane particle charge was derived in this way in \cite{Larotonda:2026jfj}, allowing the authors to determine the non-perturbative global gauge group of the type 0A orientifold theory as $Spin(32)/ \mathds{Z}_2^2 = SO(32)/ \mathds{Z}_2$. }  It is therefore natural to ask whether they are also the lightest states in perturbation theory in the bosonic orientifold. This appears to be the case, as we shall now describe.

\subsection*{Mass shift in the orientifold}

We consider the orientifold of the bosonic string with Klein bottle amplitude 
\be \mathcal{K} = \frac{1}{2 \eta^8}\Bigl( O_{32} + V_{32} + S_{32} + C_{32} \Bigr) \; , \ee
in which all the characters are symmetrised and the lowest mass states in the spinor sectors are scalars of mass $\sqrt{\frac{4}{\alpha'}}$ at tree level, in the $p$-form representations of the diagonal $SO(32)$ with $p=0$ mod $4$. 

We are interested in the lifting of the mass degeneracy of these states in perturbation theory. There is a crosscap contribution to the two-point functions $SS$ and $CC$, which contributes to the mass at order $g_s$, but the leading contribution appears at order $\sqrt{g_s}$ and is due to the expectation value of the bi-adjoint scalar $\Phi^{a\bar{b}}$ induced by its crosscap tadpole. The transverse Klein bottle amplitude, proportional to $\frac{{O}_{32}}{\eta^8}$, gives the one-point amplitude\footnote{$C_{cc}=\frac{1}{2\pi^{9/2}\as^3\kappa_{10}}=\mathcal O (g_s^{-1})$ is the crosscap normalisation, the analogue of $C_S=\mathcal O(g_s^{-2})$ for sphere amplitudes.} 
\be \mathcal{A}_{\Phi} = \frac{C_{cc}}{2\pi}(2\pi)^{10} \delta^{(10)}(k) \delta^{a\bar{b}} \ee
and we get the effective Lagrangian
\be \mathcal{L}_{\Phi} = - \partial_\mu \Phi_{a\bar{b}} \partial^\mu \Phi^{a\bar{b}} + C_{cc}  \frac{\kappa^2_{10}}{\pi} \delta_{a\bar{b}} \Phi^{a\bar{b}}- \frac{4}{3\as} f^{abc} f^{\bar{a}\bar{b}\bar{c}} \Phi_{a\bar{a}} \Phi_{b\bar{b}} \Phi_{c\bar{c}}  + \dots \ee
which gives the expectation value 
\be \langle \Phi_{a\bar{b}}\rangle = v \delta_{a\bar{b}} + \dots \ee
with
\begin{equation}
  v = \frac{2^{5/4} \sqrt{g_s}}{\pi \sqrt{30}} = \frac{\sqrt{\kappa_{10}}}{4 \sqrt{30}\pi^{11/4} \as}\; ,
\end{equation}
where we neglect higher-order corrections.\footnote{The potential energy $V_\Phi =- C_{cc}\, v \frac{496}{3\pi}$ favours the positive expectation value.}
Because the leading term is of order $\sqrt{g_s}$, one can check that the higher-order sphere and crosscap corrections are subleading, 
\be C_S \Phi^{n+2} + C_{cc}\, \Phi^n \sim g_s^{n/2{-}1}  \; . \ee
Note that it is crucial for this that the orientifold has tension. For the orientifold coupling to the bi-vector tachyon, $\Phi_{a\bar{b}}$ could not acquire an expectation value at this order. 

In the vector basis one gets 
\be \langle \Phi_{IJ\bar{K}\bar{L}}\rangle = v\bigl(  \delta_{I\bar{K}} \delta_{J\bar{L}} -\delta_{I\bar{L}} \delta_{J\bar{K}} \bigr) + \dots \ee
and the contribution to the mass follows from the three-point function \eqref{PhiSS}, which we write as a trace over the spinor indices\footnote{Note the change of sign in using $(\Gamma^{IJ})^ {\intercal} = - \Gamma^{IJ}$.}
\begin{align}
  \mathcal{L}_{S} &= - {\rm Tr} \, \partial_\mu S \partial^\mu S^\intercal - \frac{4}{\alpha'} {\rm Tr} \, S S^\intercal + \frac{1}{4\as} \Phi_{IJ,\bar{K}\bar{L}} {\rm Tr}\,  \Gamma^{IJ} S \Gamma^{\bar{K}\bar{L}} S^\intercal \nonumber \\
  &\approx  - {\rm Tr} \, \partial_\mu S \partial^\mu S^\intercal - \frac{4}{\alpha'} {\rm Tr} \, S S^\intercal + \frac{v}{2\as} {\rm Tr}\,  \Gamma^{IJ} S \Gamma_{IJ} S^\intercal \; . 
\end{align}
Using $\Gamma_{(p)} = \Gamma_{[I_1} \Gamma_{I_2} \cdots \Gamma_{I_{p}]}$ and the relation 
\be \frac18 \Gamma^{IJ} \Gamma_{(4p)} \Gamma_{IJ} \Gamma_{(4p)} =\Bigl( 4-8(p-4)^2\Bigr)  \Gamma_{(4p)}  \Gamma_{(4p)} \ee
one obtains the mass of the $4p$-forms of $SO(32)$, 
\be m_{4p}^2 = \frac{4}{\alpha'} +\frac{4 v}{\as} \bigl( 8(p-4)^2-4 \bigr)  + \mathcal{O}(g_s)\; . \ee
The correction is positive for all $p$ except $p=4$, i.e. for the 16-forms. The lightest states in this class are therefore the 16-forms, which should thus be stable. This precisely matches the states of the uncharged D0$^+$-brane on the 0A orientifold side. 

A similar computation gives the mass shift of the bi-adjoint scalar. Expanding around the expectation value $\langle \Phi_{a\bar{b}}\rangle = v \delta_{a\bar{b}}$, the quadratic contribution to the Lagrangian is
\begin{equation}
  \mathcal L_\Phi = -\frac{4v}{\as} f^{abc} f^{\bar a \bar b c}\delta \Phi^{a \bar a}\delta \Phi^{b \bar b},
\end{equation}
leading to a mass matrix for the Narain moduli $\delta \Phi^{a \bar a}$ of the form
\begin{equation}
  M^2_{a \bar a, b \bar b} = \frac{4v}{\as} f^{abc} f^{\bar a \bar b c} = - \frac{4v}{\as} t^c \otimes t^c \,.
\end{equation}
Then, using the decomposition of the symmetric tensor product of two adjoint representations of $SO(32)$,
\begin{equation}
 {\rm Sym}^2  \Lambda^2 =\Lambda^0 \oplus \Lambda^{1,1} \oplus \Lambda^4 \oplus \Lambda^{2,2} \,,
\end{equation}
and the fact that 
\begin{equation}
 t^a \otimes t^a  = \frac{1}{2} \Bigl( \mathds{1}  \otimes t^a+t^a  \otimes \mathds{1}\Bigr) \Bigl( \mathds{1}  \otimes t^a+t^a  \otimes \mathds{1}\Bigr)  -\frac{1}{2} \Bigl( \mathds{1}\otimes t^a t_a  + t^a t_a \otimes \mathds{1} \Bigr) = C_2 - \bigl( C_2\otimes \mathds{1}+  \mathds{1} \otimes C_2 \bigr) \,,
\end{equation}
is determined by the quadratic Casimir 
\be C_2(\lambda) = \frac{1}{2} (\lambda,\lambda) + (\varrho,\lambda)\; , \ee
of the irreducible representation of weight $\lambda$ in the tensor product, we obtain the mass matrix
\begin{equation}
  M^2 = \frac{4v}{\as}\diag(60, 28\cdot \one_{\bf 527},4 \cdot \one_{\bf 35960},-2\cdot \one_{\bf 86768}) +\mathcal O(g_s) \,.
\end{equation}
We observe that the $\Lambda^{2,2}$ representation has an instability arising at order $\sqrt{g_s}$, suggesting  that the bi-adjoint scalar $\Phi$ should roll  to  a non-trivial vev $\langle\Phi_{a\bar b}\rangle=v\delta_{a\bar b}+\varphi_{a\bar b}$, where $\varphi_{a\bar b}\in \Lambda^{2,2}$.
 This would break the $SO(32)$ gauge group.  However, one cannot reach this conclusion without considering the simultaneous condensation of the tachyons $T$ and $V$. The duality with the type 0A orientifold requires all bi-adjoint scalars to decouple at strong coupling. 
Given that we do not understand this mechanism, the lifting of the degeneracy of the bi-spinor states should be taken with a grain of salt, although we find the agreement of the lowest mass state with the 0A  D0$^+$-particle  striking. 

\acknowledgments

We would like to thank A. Sagnotti and C. Vafa for valuable discussions. 
This work was supported in part by the IRP UCMN France--USA.   We used Claude (Anthropic) to brainstorm and check ideas, but all reasoning and computations were eventually done by hand.

\appendix

\section{\texorpdfstring{$(-1)^{F_L}$}{(-1)FL} in the type 0A orientifold}
\label{CCsym0A} 
One way to determine the action of $(-1)^{F_L}$ on the D9 fields in the type 0A orientifold is to take the freely acting orbifold of the theory on a circle by the combined action of $(-1)^{F_L}$ and a half-period translation $\delta$. We analyse in this Appendix the orientifold of the orbifold type 0A theory by $(-1)^{F_L} \delta$ and prove that the resulting theory is consistent if and only if the fields in the $O_8$ sector of the D9$^-$ spectrum are odd under the action of $(-1)^{F_L}$.  A relevant similar analysis in a slightly different context
can be found in  \cite{Altavista:2026evd}.  

\vskip 2mm

The symmetry $(-1)^{F_L}$ acts as $+1$ on the NS-NS sector
$|O_8|^2+|V_8|^2$ and as $-1$ on the R-R sector
$\bar S_8C_8+\bar C_8S_8$. We consider the orbifold theory on a circle with respect to the  combined action of $(-1)^{F_L}$ and  the half-period shift
$\delta:\ X\to X+\pi R$ along the circle. The
insertion of $(-1)^{F_L}\delta$ in the trace gives
\begin{equation}
\Big(|O_8|^2+|V_8|^2-\bar S_8C_8-\bar C_8S_8\Big)\,(-1)^m\Lambda_{m,n}\, ,
\end{equation}
where 
\begin{equation}
\Lambda_{m+a,\,n+b}=\sum_{m,n\in\mathbb{Z}}
q^{\frac{\alpha'}{4}p_L^2}\,\bar q^{\frac{\alpha'}{4}p_R^2}\,,\qquad
p_{L,R}=\frac{m+a}{R}\pm\frac{(n+b)R}{\alpha'}\, .
\end{equation}
Adding the twisted sector gives the torus partition function
\begin{equation}
\begin{aligned}
\mathcal{T} \sim {}&\big(|O_8|^2+|V_8|^2\big)\,\Lambda_{2m,\,n}
+\big(\bar S_8C_8+\bar C_8S_8\big)\,\Lambda_{2m+1,\,n}\\
&+\big(|S_8|^2+|C_8|^2\big)\,\Lambda_{2m,\,n+\frac12}
+\big(O_8\bar V_8+V_8\bar O_8\big)\,\Lambda_{2m+1,\,n+\frac12}\, .
\end{aligned}
\label{eq:torus}
\end{equation}
Because $\Omega$ exchanges $\bar S_8C_8$ and $\bar C_8S_8$, and the twisted sectors
have $n+\tfrac{1}{2}\neq 0$, only the untwisted NS-NS sector contributes to the Klein bottle amplitudes 
\bea
\mathcal{K}& \sim &\tfrac{1}{2}\,(O_8+V_8)\,P_{2m} \, , \nonumber \\
\tilde{\mathcal{K}} &\sim& \frac{2^5}{4}\,\frac{R}{\sqrt{\alpha'}}\,(O_8+V_8)\,W_n\, ,
\label{eq:K}
\eea
where we use the  notation
\begin{equation}
P_m=\sum_{m}e^{-\pi\tau_2\,\alpha' m^2/R^2}\,,\qquad
W_n=\sum_{n}e^{-\pi\ell\, n^2R^2/2\alpha'}\, . 
\end{equation}

Take $N$ D9$^-$-branes with trivial action of $(-1)^{F_L}$ on the Chan--Paton charges.
The open strings carry momentum $m/R$, on which $\delta=(-1)^m$. The most
general action of $(-1)^{F_L}$ on the oscillators compatible with the fusion rules is
$(-1)^{F_L}=+1$ on $V_8$, which contains the identity, and $(-1)^{F_L}=\epsilon_O = \pm 1$ on
$O_8$. Then
\begin{equation}
\mathcal{A}_{99} \sim \frac{N^2}{4}\Big[(O_8+V_8)\,P_m+(V_8+\epsilon_O\,O_8)\,(-1)^mP_m\Big]\, ,
\end{equation}
and the transverse amplitude is \begin{equation}
\tilde{\mathcal{A}}_{99} \sim \frac{2^{-5}}{4}\,\frac{R}{\sqrt{\alpha'}} \,N^2\times
\begin{cases}
(O_8+V_8)\,W_n+(O_8+V_8)\,W_{n+\frac12}\,, & \epsilon_O=+1\,,\\[4pt]
(O_8+V_8)\,W_n-(S_8+C_8)\,W_{n+\frac12}\,, & \epsilon_O=-1\, .
\end{cases}
\end{equation}
The D9$^-$-branes only couple to left-right symmetric states of zero momentum.
In \eqref{eq:torus} the states of zero momentum and half-integer winding are
$|S_8|^2+|C_8|^2$ only, fixing therefore $\epsilon_O = -1$ as the unique consistent choice. We have therefore 
\begin{align}
\mathcal{A}_{99}&\sim\frac{N^2}{2}\Big[V_8\,P_{2m}+O_8\,P_{2m+1}\Big]\,,\label{eq:A}\\
\tilde{\mathcal{A}}_{99}&\sim\frac{2^{-5}}{4}\,\frac{R}{\sqrt{\alpha'}} \,N^2\Big[(O_8+V_8)\,W_n-(S_8+C_8)\,W_{n+\frac12}\Big]\, .
\label{eq:At}
\end{align}
We conclude already that $(-1)^{F_L}$ acts as $\epsilon_O =-1$ on the $O_8$ sector in the type 0A orientifold theory.

The transverse M\"obius compatible with the transverse Klein amplitude  is
\begin{equation}
\tilde{\mathcal{M}}_9 \sim -\frac{N}{2}\,\frac{R}{\sqrt{\alpha'}} \Big[(\hat{V}_8+\hat{O}_8)\,W_{2n}
+(\eta_V\,\hat{V}_8+\eta_O\,\hat{O}_8)\,W_{2n+1}\Big]\, ,
\end{equation}
and the compatibility of the direct M\"obius \begin{equation}
\mathcal{M}_9 \sim -\frac{N}{4}\Big[(\hat{V}_8-\hat{O}_8)\,P_m+(\eta_V\,\hat{V}_8-\eta_O\,\hat{O}_8)\,(-1)^mP_m\Big]\, ,
\end{equation}
with the type 0A orientifold in ten dimensions fixes $\eta_V=+1$ and $\eta_O=-1$, so that
\begin{align}
\tilde{\mathcal{M}}_9&\sim -\frac{N}{2}\,\frac{R}{\sqrt{\alpha'}}  \Big[(\hat{V}_8+\hat{O}_8)\,W_{2n}+(\hat{V}_8-\hat{O}_8)\,W_{2n+1}\Big]\,,
\label{eq:Mt}\\
\mathcal{M}_9&\sim -\frac{N}{2}\,\hat{V}_8\,P_{2m}+\frac{N}{2}\,\hat{O}_8\,P_{2m+1}\, .
\label{eq:M}
\end{align}
One checks that the tadpole cancellation fixes the number of D9$^-$ to $N=32$ as in ten dimensions. 

\vskip 2mm

One cannot analyse the action of $(-1)^{F_L}$ on the D0$^+$-brane with this orbifold, and one has to rely on the action of $(-1)^{F_L}$ on higher-dimensional branes that can wrap the circle on which the half-period shift  acts. One way to do this is to analyse the tachyon kink of two D1$^+$-branes wrapping the circle, but we shall instead rely on Bott periodicity and analyse the action of $(-1)^{F_L}$ on the uncharged D8$^+$-brane. Both analyses lead consistently to the same result, but the latter is more direct and follows from the partition function.

The partition functions for $d$ uncharged D8$^+$ branes in the orbifold of the orientifold are
\be \mathcal{A}_{88} \sim \frac{d^2}{2} \bigl( O_8 + V_8 \bigr) P_m \; , \qquad \mathcal{M}_8 \sim - \frac{d}{2} \bigl( \hat{O}_7 \hat{O}_1 + \hat{V}_7 \hat{V}_1 \bigr)P_m - \frac{d}{2} \bigl( \hat{V}_7 \hat{O}_1 - \hat{O}_7 \hat{V}_1 \bigr) (-1)^m P_m \; , \ee
with transverse amplitudes 
\be \tilde{\mathcal{A}}_{88} \sim \frac{2^{- \frac{9}{2}}}{2} \,\frac{R}{\sqrt{\alpha'}}d^2  \bigl(  O_8 + V_8 \bigr) W_n \, , \  \tilde{\mathcal{M}}_8 \sim - \frac{d}{\sqrt{2}}   \,\frac{R}{\sqrt{\alpha'}}  \bigl(  ( \hat{V}_7 \hat{O}_1 - \hat{O}_7 \hat{V}_1) W_n - (  \hat{O}_7 \hat{O}_1 + \hat{V}_7 \hat{V}_1) (-1)^n W_n \bigr) \; . \ee
The D8-D9 amplitude is 
\be \mathcal{A}_{89} \sim - N  d S'_7 ( O_1 + V_1) P_m \; , \quad \tilde{\mathcal{A}}_{89} \sim \frac{2^{-5}}{\sqrt{2}} \,\frac{R}{\sqrt{\alpha'}}   N  d \bigl(  - O_7 O_1 + V_7 V_1+V_7 O_1-O_7 V_1 \bigr)  W_n \; . \ee
Starting from the $m$ uncharged D8$^+$-branes on the ten-dimensional orientifold  in \eqref{ampdms2}
\begin{eqnarray}
&& {\cal A}_{88} \sim  m {\bar m} \bigl(V_{7} O_{1}+ O_{7} V_{1}\bigr) + \frac{m^2+{\bar m}^2}{2} (O_{7} O_{1}+ V_{7} V_{1})  \ , \nonumber \\
&& {{\cal M}}_{8} \sim  - 
\frac{m + {\bar m}}{2}
({\hat O}_{7} {\hat O}_{1}+ {\hat V}_{7} {\hat V}_{1})
\ , \qquad  {\cal A}_{89}  \sim -N  (m + {\bar m})  S'_{7} \bigl(O_{1}+V_{1}\bigr) \ , 
\end{eqnarray}
one finds that $(-1)^{F_L}$ acts as a charge conjugation that maps Chan--Paton charges to their complex conjugate. In particular, the gauge field and the transverse scalar D8$^+$-D8$^+$ states transform as 
\be (-1)^{F_L} A_\mu(-1)^{F_L}   = - A_\mu^\intercal \; , \qquad  (-1)^{F_L} X^M (-1)^{F_L} = X^{M \intercal} \; , \ee
while the massless D8$^+$-D9$^-$ spinor states transform as
\be (-1)^{F_L} b^I_\alpha (-1)^{F_L}  = b^I_\alpha{}^\dagger \; , \qquad  (-1)^{F_L}  b^I_\alpha{}^\dagger (-1)^{F_L}   = b^I_\alpha \; . \ee
The transformation of the uncharged D0$^+$-brane states is the same, and in particular for a single uncharged D0$^+$-brane  one gets 
\be (-1)^{F_L} A_0  (-1)^{F_L} = - A_0 \; , \quad  (-1)^{F_L} X^M (-1)^{F_L} = X^{M} \; ,\quad (-1)^{F_L} b^I (-1)^{F_L}  = b_I^\dagger \; .  \ee

\bibliographystyle{JHEP}

\begin{thebibliography}{10}

\bibitem{Font:1990}
A.~Font, L.~E. Ib{\'a}{\~n}ez, D.~L{\"u}st and F.~Quevedo, \emph{{Strong-weak
  coupling duality and nonperturbative effects in string theory}}, {\emph{Phys.
  Lett. B} {\bfseries 249} (1990) 35}.

\bibitem{Sen:1994}
A.~Sen, \emph{{Strong-weak coupling duality in four-dimensional string
  theory}}, {\emph{Int. J. Mod. Phys. A} {\bfseries 9} (1994) 3707}
  [\href{https://arxiv.org/abs/hep-th/9402002}{{\ttfamily hep-th/9402002}}].

\bibitem{HullTownsend:1994}
C.~M. Hull and P.~K. Townsend, \emph{{Unity of superstring dualities}},
  {\emph{Nucl. Phys. B} {\bfseries 438} (1995) 109}
  [\href{https://arxiv.org/abs/hep-th/9410167}{{\ttfamily hep-th/9410167}}].

\bibitem{Witten:1995}
E.~Witten, \emph{{String theory dynamics in various dimensions}}, {\emph{Nucl.
  Phys. B} {\bfseries 443} (1995) 85}
  [\href{https://arxiv.org/abs/hep-th/9503124}{{\ttfamily hep-th/9503124}}].

\bibitem{Dabholkar:1995}
A.~Dabholkar, \emph{{Ten-dimensional heterotic string as a soliton}},
  {\emph{Phys. Lett. B} {\bfseries 357} (1995) 307}
  [\href{https://arxiv.org/abs/hep-th/9506160}{{\ttfamily hep-th/9506160}}].

\bibitem{Hull:1995}
C.~M. Hull, \emph{{String-string duality in ten dimensions}}, {\emph{Phys.
  Lett. B} {\bfseries 357} (1995) 545}
  [\href{https://arxiv.org/abs/hep-th/9506194}{{\ttfamily hep-th/9506194}}].

\bibitem{Polchinski:1995df}
J.~Polchinski and E.~Witten, \emph{{Evidence for heterotic - type I string
  duality}}, \href{https://doi.org/10.1016/0550-3213(95)00614-1}{\emph{Nucl.
  Phys. B} {\bfseries 460} (1996) 525}
  [\href{https://arxiv.org/abs/hep-th/9510169}{{\ttfamily hep-th/9510169}}].

\bibitem{Polchinski:1995}
J.~Polchinski, \emph{{Dirichlet branes and Ramond-Ramond charges}},
  {\emph{Phys. Rev. Lett.} {\bfseries 75} (1995) 4724}
  [\href{https://arxiv.org/abs/hep-th/9510017}{{\ttfamily hep-th/9510017}}].

\bibitem{Sen:1998tt}
A.~Sen, \emph{{SO(32) spinors of type I and other solitons on brane -
  anti-brane pair}},
  \href{https://doi.org/10.1088/1126-6708/1998/09/023}{\emph{JHEP} {\bfseries
  09} (1998) 023} [\href{https://arxiv.org/abs/hep-th/9808141}{{\ttfamily
  hep-th/9808141}}].

\bibitem{Sen:1998ki}
A.~Sen, \emph{{Type I D particle and its interactions}},
  \href{https://doi.org/10.1088/1126-6708/1998/10/021}{\emph{JHEP} {\bfseries
  10} (1998) 021} [\href{https://arxiv.org/abs/hep-th/9809111}{{\ttfamily
  hep-th/9809111}}].

\bibitem{Witten:1998cd}
E.~Witten, \emph{{D-branes and K-theory}},
  \href{https://doi.org/10.1088/1126-6708/1998/12/019}{\emph{JHEP} {\bfseries
  12} (1998) 019} [\href{https://arxiv.org/abs/hep-th/9810188}{{\ttfamily
  hep-th/9810188}}].

\bibitem{Dixon:1986iz}
L.~J. Dixon and J.~A. Harvey, \emph{{String Theories in Ten-Dimensions Without
  Space-Time Supersymmetry}},
  \href{https://doi.org/10.1016/0550-3213(86)90619-X}{\emph{Nucl. Phys. B}
  {\bfseries 274} (1986) 93}.

\bibitem{Seiberg:1986by}
N.~Seiberg and E.~Witten, \emph{{Spin Structures in String Theory}},
  \href{https://doi.org/10.1016/0550-3213(86)90297-X}{\emph{Nucl. Phys. B}
  {\bfseries 276} (1986) 272}.

\bibitem{Alvarez-Gaume:1986ghj}
L.~Alvarez-Gaume, P.~H. Ginsparg, G.~W. Moore and C.~Vafa, \emph{{An O(16)
  $\times$ O(16) Heterotic String}},
  \href{https://doi.org/10.1016/0370-2693(86)91524-8}{\emph{Phys. Lett. B}
  {\bfseries 171} (1986) 155}.

\bibitem{bianchi-sagnotti}
M.~Bianchi and A.~Sagnotti, \emph{{On the systematics of open string
  theories}}, \href{https://doi.org/10.1016/0370-2693(90)91894-H}{\emph{Phys.
  Lett. B} {\bfseries 247} (1990) 517}.

\bibitem{Sagnotti:1995ga}
A.~Sagnotti, \emph{{Some properties of open string theories}},  in
  \emph{{International Workshop on Supersymmetry and Unification of Fundamental
  Interactions (SUSY 95)}}, pp.~473--484, 9, 1995,
  \href{https://arxiv.org/abs/hep-th/9509080}{{\ttfamily hep-th/9509080}}.

\bibitem{Sagnotti:1996qj}
A.~Sagnotti, \emph{{Surprises in open string perturbation theory}},
  \href{https://doi.org/10.1016/S0920-5632(97)00344-7}{\emph{Nucl. Phys. B
  Proc. Suppl.} {\bfseries 56} (1997) 332}
  [\href{https://arxiv.org/abs/hep-th/9702093}{{\ttfamily hep-th/9702093}}].

\bibitem{Sugimoto:1999tx}
S.~Sugimoto, \emph{{Anomaly cancellations in type I D-9 - anti-D-9 system and
  the USp(32) string theory}},
  \href{https://doi.org/10.1143/PTP.102.685}{\emph{Prog. Theor. Phys.}
  {\bfseries 102} (1999) 685}
  [\href{https://arxiv.org/abs/hep-th/9905159}{{\ttfamily hep-th/9905159}}].

\bibitem{Mourad:2017rrl}
J.~Mourad and A.~Sagnotti, \emph{{An Update on Brane Supersymmetry Breaking}},
  \href{https://arxiv.org/abs/1711.11494}{{\ttfamily 1711.11494}}.

\bibitem{Basile:2021vxh}
I.~Basile, \emph{{Supersymmetry breaking and stability in string vacua: Brane
  dynamics, bubbles and the swampland}},
  \href{https://doi.org/10.1007/s40766-021-00024-9}{\emph{Riv. Nuovo Cim.}
  {\bfseries 44} (2021) 499}
  [\href{https://arxiv.org/abs/2107.02814}{{\ttfamily 2107.02814}}].

\bibitem{Leone:2025mwo}
G.~Leone and S.~Raucci, \emph{{Aspects of strings without spacetime
  supersymmetry}}, \href{https://doi.org/10.1007/s40766-025-00078-z}{\emph{Riv.
  Nuovo Cim.} {\bfseries 49} (2026) 75}
  [\href{https://arxiv.org/abs/2509.24703}{{\ttfamily 2509.24703}}].

\bibitem{Angelantonj:2024tns}
C.~Angelantonj and I.~Florakis, \emph{{A Lightning Introduction to String
  Theory}},  (2024), \href{https://arxiv.org/abs/2406.09508}{{\ttfamily
  2406.09508}}, \href{https://doi.org/10.1007/978-981-19-3079-9_53-1}{DOI}.

\bibitem{Dudas:2025ubq}
E.~Dudas, J.~Mourad and A.~Sagnotti, \emph{{Supersymmetry breaking with fields,
  strings and branes}},
  \href{https://doi.org/10.1016/j.physrep.2026.02.005}{\emph{Phys. Rept.}
  {\bfseries 1175} (2026) 1}
  [\href{https://arxiv.org/abs/2511.04367}{{\ttfamily 2511.04367}}].

\bibitem{Blum:1997cs}
J.~D. Blum and K.~R. Dienes, \emph{{Duality without supersymmetry: The Case of
  the SO(16) x SO(16) string}},
  \href{https://doi.org/10.1016/S0370-2693(97)01172-6}{\emph{Phys. Lett. B}
  {\bfseries 414} (1997) 260}
  [\href{https://arxiv.org/abs/hep-th/9707148}{{\ttfamily hep-th/9707148}}].

\bibitem{Blum:1997gw}
J.~D. Blum and K.~R. Dienes, \emph{{Strong / weak coupling duality relations
  for nonsupersymmetric string theories}},
  \href{https://doi.org/10.1016/S0550-3213(97)00803-1}{\emph{Nucl. Phys. B}
  {\bfseries 516} (1998) 83}
  [\href{https://arxiv.org/abs/hep-th/9707160}{{\ttfamily hep-th/9707160}}].

\bibitem{Bergman:1999km}
O.~Bergman and M.~R. Gaberdiel, \emph{{Dualities of type 0 strings}},
  \href{https://doi.org/10.1088/1126-6708/1999/07/022}{\emph{JHEP} {\bfseries
  07} (1999) 022} [\href{https://arxiv.org/abs/hep-th/9906055}{{\ttfamily
  hep-th/9906055}}].

\bibitem{Baykara:2026gem}
Z.~K. Baykara, E.~Dudas and C.~Vafa, \emph{{M-theory on $S^1\vee S^1$ as Type
  0A}},  \href{https://arxiv.org/abs/2603.13468}{{\ttfamily 2603.13468}}.

\bibitem{Antoniadis:1998ki}
I.~Antoniadis, E.~Dudas and A.~Sagnotti, \emph{{Supersymmetry breaking, open
  strings and M theory}},
  \href{https://doi.org/10.1016/S0550-3213(98)00806-2}{\emph{Nucl. Phys. B}
  {\bfseries 544} (1999) 469}
  [\href{https://arxiv.org/abs/hep-th/9807011}{{\ttfamily hep-th/9807011}}].

\bibitem{Bergman:1997rf}
O.~Bergman and M.~R. Gaberdiel, \emph{{A Nonsupersymmetric open string theory
  and S duality}},
  \href{https://doi.org/10.1016/S0550-3213(97)00309-X}{\emph{Nucl. Phys. B}
  {\bfseries 499} (1997) 183}
  [\href{https://arxiv.org/abs/hep-th/9701137}{{\ttfamily hep-th/9701137}}].

\bibitem{rome3}
M.~Bianchi and A.~Sagnotti, \emph{{Twist symmetry and open string Wilson
  lines}}, \href{https://doi.org/10.1016/0550-3213(91)90271-X}{\emph{Nucl.
  Phys. B} {\bfseries 361} (1991) 519}.

\bibitem{Dudas:2001wd}
E.~Dudas, J.~Mourad and A.~Sagnotti, \emph{{Charged and uncharged D-branes in
  various string theories}},
  \href{https://doi.org/10.1016/S0550-3213(01)00552-1}{\emph{Nucl. Phys. B}
  {\bfseries 620} (2002) 109}
  [\href{https://arxiv.org/abs/hep-th/0107081}{{\ttfamily hep-th/0107081}}].

\bibitem{augusto}
A.~Sagnotti, \emph{{Open Strings and their Symmetry Groups}},  in \emph{{NATO
  Advanced Summer Institute on Nonperturbative Quantum Field Theory (Cargese
  Summer Institute)}}, 9, 1987,
  \href{https://arxiv.org/abs/hep-th/0208020}{{\ttfamily hep-th/0208020}}.

\bibitem{rome1}
G.~Pradisi and A.~Sagnotti, \emph{{Open String Orbifolds}},
  \href{https://doi.org/10.1016/0370-2693(89)91369-5}{\emph{Phys. Lett. B}
  {\bfseries 216} (1989) 59}.

\bibitem{carlo-review}
C.~Angelantonj and A.~Sagnotti, \emph{{Open strings}},
  \href{https://doi.org/10.1016/S0370-1573(02)00273-9}{\emph{Phys. Rept.}
  {\bfseries 371} (2002) 1}
  [\href{https://arxiv.org/abs/hep-th/0204089}{{\ttfamily hep-th/0204089}}].

\bibitem{Marcus:1986cm}
N.~Marcus and A.~Sagnotti, \emph{{Group Theory from Quarks at the Ends of
  Strings}}, \href{https://doi.org/10.1016/0370-2693(87)90705-2}{\emph{Phys.
  Lett. B} {\bfseries 188} (1987) 58}.

\bibitem{Douglas:1986eu}
M.~R. Douglas and B.~Grinstein, \emph{{Dilaton Tadpole for the Open Bosonic
  String}}, \href{https://doi.org/10.1016/0370-2693(87)91416-X}{\emph{Phys.
  Lett. B} {\bfseries 183} (1987) 52}.

\bibitem{Weinberg:1987ie}
S.~Weinberg, \emph{{Cancellation of One Loop Divergences in SO(8192) String
  Theory}}, \href{https://doi.org/10.1016/0370-2693(87)91096-3}{\emph{Phys.
  Lett. B} {\bfseries 187} (1987) 278}.

\bibitem{Michishita:1999it}
Y.~Michishita, \emph{{D0-branes in SO(32)$\times$SO(32) open type 0 string
  theory}}, \href{https://doi.org/10.1016/S0370-2693(99)01123-5}{\emph{Phys.
  Lett. B} {\bfseries 466} (1999) 161}
  [\href{https://arxiv.org/abs/hep-th/9907094}{{\ttfamily hep-th/9907094}}].

\bibitem{Altavista:2026evd}
C.~Altavista, E.~Anastasi, S.~Raucci, A.~M. Uranga and C.~Wang,
  \emph{{Ho{\v{r}}ava-Witten theory on ${\mathbf{S}}^1\vee{\mathbf{S}}^1$ as
  type 0 orientifold}},  \href{https://arxiv.org/abs/2603.25786}{{\ttfamily
  2603.25786}}.

\bibitem{Altavista:2026brr}
C.~Altavista, S.~Raucci, A.~M. Uranga and C.~Wang, \emph{{Heterotic
  ouroboros}}, \href{https://doi.org/10.1007/JHEP07(2026)145}{\emph{JHEP}
  {\bfseries 07} (2026) 145}
  [\href{https://arxiv.org/abs/2604.22915}{{\ttfamily 2604.22915}}].

\bibitem{Baykara:2026vdc}
Z.~K. Baykara, M.~Delgado, E.~Dudas, H.~P. De~Freitas and C.~Vafa, \emph{{A
  Duality Web for Non-Supersymmetric Strings}},
  \href{https://arxiv.org/abs/2604.07433}{{\ttfamily 2604.07433}}.

\bibitem{Fraiman:2026ltu}
B.~Fraiman, V.~Larotonda, L.~Lin and S.~Raucci, \emph{{Non-supersymmetric
  dualities beyond the gauge algebra}},
  \href{https://doi.org/10.1007/JHEP10(2026)149}{\emph{JHEP} {\bfseries 10}
  (2026) 149} [\href{https://arxiv.org/abs/2606.30712}{{\ttfamily
  2606.30712}}].

\bibitem{Larotonda:2026jfj}
V.~Larotonda and S.~Raucci, \emph{{Gauge groups of type 0 orientifolds}},
  \href{https://arxiv.org/abs/2611.33275}{{\ttfamily 2611.33275}}.

\bibitem{David:2001nq}
J.~R. David, S.~Minwalla and C.~Nunez, \emph{{Fermions in bosonic string
  theories}}, \href{https://doi.org/10.1088/1126-6708/2001/09/001}{\emph{JHEP}
  {\bfseries 09} (2001) 001}
  [\href{https://arxiv.org/abs/hep-th/0107165}{{\ttfamily hep-th/0107165}}].

\bibitem{nsw}
K.~S. Narain, M.~H. Sarmadi and E.~Witten, \emph{{A Note on Toroidal
  Compactification of Heterotic String Theory}},
  \href{https://doi.org/10.1016/0550-3213(87)90001-0}{\emph{Nucl. Phys. B}
  {\bfseries 279} (1987) 369}.

\bibitem{Englert:1985ws}
F.~Englert and A.~Neveu, \emph{{Non-abelian Compactification of the Interacting
  Bosonic String}},
  \href{https://doi.org/10.1016/0370-2693(85)90294-1}{\emph{Phys. Lett. B}
  {\bfseries 163} (1985) 349}.

\bibitem{narain}
K.~S. Narain, \emph{{New Heterotic String Theories in Uncompactified Dimensions
  {\ensuremath{<}} 10}},
  \href{https://doi.org/10.1016/0370-2693(86)90682-9}{\emph{Phys. Lett. B}
  {\bfseries 169} (1986) 41}.

\bibitem{Elitzur:1986ye}
S.~Elitzur, E.~Gross, E.~Rabinovici and N.~Seiberg, \emph{{Aspects of
  Bosonization in String Theory}},
  \href{https://doi.org/10.1016/0550-3213(87)90281-1}{\emph{Nucl. Phys. B}
  {\bfseries 283} (1987) 413}.

\bibitem{Maharana:1992my}
J.~Maharana and J.~H. Schwarz, \emph{{Noncompact symmetries in string theory}},
  \href{https://doi.org/10.1016/0550-3213(93)90387-5}{\emph{Nucl. Phys. B}
  {\bfseries 390} (1993) 3}
  [\href{https://arxiv.org/abs/hep-th/9207016}{{\ttfamily hep-th/9207016}}].

\bibitem{Aldazabal:2016Enhancement}
G.~Aldazabal, M.~Gra{\~n}a, S.~Iguri, M.~Mayo, C.~Nu{\~n}ez and J.~A. Rosabal,
  \emph{{Enhanced gauge symmetry and winding modes in double field theory}},
  \href{https://doi.org/10.1007/JHEP03(2016)093}{\emph{JHEP} {\bfseries 03}
  (2016) 093} [\href{https://arxiv.org/abs/1510.07644}{{\ttfamily
  1510.07644}}].

\bibitem{Cagnacci:2017Tori}
Y.~Cagnacci, M.~Gra{\~n}a, S.~Iguri and C.~N{\'u}{\~n}ez, \emph{{The bosonic
  string on string-size tori from double field theory}},
  \href{https://doi.org/10.1007/JHEP06(2017)005}{\emph{JHEP} {\bfseries 06}
  (2017) 005} [\href{https://arxiv.org/abs/1704.04242}{{\ttfamily
  1704.04242}}].

\bibitem{Kostelecky:1990Closed}
V.~A. Kosteleck{\'y} and S.~Samuel, \emph{{Collective physics in the closed
  bosonic string}}, \href{https://doi.org/10.1103/PhysRevD.42.1289}{\emph{Phys.
  Rev. D} {\bfseries 42} (1990) 1289}.

\bibitem{Tseytlin:1991Tachyon}
A.~A. Tseytlin, \emph{On the tachyonic terms in the string effective action},
  \href{https://doi.org/10.1016/0370-2693(91)90355-T}{\emph{Phys. Lett. B}
  {\bfseries 264} (1991) 311}.

\bibitem{Belopolsky:1994CSFT}
A.~Belopolsky and B.~Zwiebach, \emph{Off-shell closed string amplitudes:
  Towards a computation of the tachyon potential},
  \href{https://doi.org/10.1016/0550-3213(95)00094-9}{\emph{Nucl. Phys. B}
  {\bfseries 442} (1995) 494}
  [\href{https://arxiv.org/abs/hep-th/9409015}{{\ttfamily hep-th/9409015}}].

\bibitem{Belopolsky:1995Potential}
A.~Belopolsky, \emph{{Effective tachyonic potential in closed string field
  theory}}, \href{https://doi.org/10.1016/0550-3213(95)00181-Q}{\emph{Nucl.
  Phys. B} {\bfseries 448} (1995) 245}
  [\href{https://arxiv.org/abs/hep-th/9412106}{{\ttfamily hep-th/9412106}}].

\bibitem{Yang:2005Marginal}
H.~Yang and B.~Zwiebach, \emph{Testing closed string field theory with marginal
  fields}, \href{https://doi.org/10.1088/1126-6708/2005/06/038}{\emph{JHEP}
  {\bfseries 06} (2005) 038}
  [\href{https://arxiv.org/abs/hep-th/0501142}{{\ttfamily hep-th/0501142}}].

\bibitem{Yang:2005Vacuum}
H.~Yang and B.~Zwiebach, \emph{A closed string tachyon vacuum?},
  \href{https://doi.org/10.1088/1126-6708/2005/09/054}{\emph{JHEP} {\bfseries
  09} (2005) 054} [\href{https://arxiv.org/abs/hep-th/0506077}{{\ttfamily
  hep-th/0506077}}].

\bibitem{Yang:2005Rolling}
H.~Yang and B.~Zwiebach, \emph{{Rolling closed string tachyons and the big
  crunch}}, \href{https://doi.org/10.1088/1126-6708/2005/08/046}{\emph{JHEP}
  {\bfseries 08} (2005) 046}
  [\href{https://arxiv.org/abs/hep-th/0506076}{{\ttfamily hep-th/0506076}}].

\bibitem{Garousi:2026nvz}
M.~R. Garousi, \emph{{Tachyon couplings from S-matrix elements in bosonic
  string theory}},  \href{https://arxiv.org/abs/2608.10667}{{\ttfamily
  2608.10667}}.

\bibitem{Garousi:2026FourDerivative}
M.~R. Garousi, \emph{{Tachyon-massless couplings at order $\alpha'$ in bosonic
  string theory}}, \href{https://doi.org/10.1007/JHEP10(2026)258}{\emph{JHEP}
  {\bfseries 10} (2026) 258}
  [\href{https://arxiv.org/abs/2609.07221}{{\ttfamily 2609.07221}}].

\bibitem{Garousi:2026sxb}
M.~R. Garousi, \emph{{Tachyon and massless sectors of the bosonic string
  effective action}},  \href{https://arxiv.org/abs/2610.38364}{{\ttfamily
  2610.38364}}.

\bibitem{Garousi:2026Expansion}
M.~R. Garousi, \emph{{The $\alpha'$-expansion of tachyonic S-matrix elements}},
   \href{https://arxiv.org/abs/2612.28025}{{\ttfamily 2612.28025}}.

\bibitem{Zwiebach:1992CSFT}
B.~Zwiebach, \emph{{Closed string field theory: Quantum action and the
  Batalin-Vilkovisky master equation}},
  \href{https://doi.org/10.1016/0550-3213(93)90388-6}{\emph{Nucl. Phys. B}
  {\bfseries 390} (1993) 33}
  [\href{https://arxiv.org/abs/hep-th/9206084}{{\ttfamily hep-th/9206084}}].

\bibitem{Ghoshal:1991Gauge}
D.~Ghoshal and A.~Sen, \emph{Gauge and general coordinate invariance in
  non-polynomial closed string field theory},
  \href{https://doi.org/10.1016/0550-3213(92)90517-F}{\emph{Nucl. Phys. B}
  {\bfseries 380} (1992) 103}
  [\href{https://arxiv.org/abs/hep-th/9110038}{{\ttfamily hep-th/9110038}}].

\bibitem{Klebanov:1998yya}
I.~R. Klebanov and A.~A. Tseytlin, \emph{{D-branes and dual gauge theories in
  type 0 strings}},
  \href{https://doi.org/10.1016/S0550-3213(99)00041-3}{\emph{Nucl. Phys. B}
  {\bfseries 546} (1999) 155}
  [\href{https://arxiv.org/abs/hep-th/9811035}{{\ttfamily hep-th/9811035}}].

\bibitem{Garousi:1999fu}
M.~R. Garousi, \emph{{String scattering from D-branes in type 0 theories}},
  \href{https://doi.org/10.1016/S0550-3213(99)00152-2}{\emph{Nucl. Phys. B}
  {\bfseries 550} (1999) 225}
  [\href{https://arxiv.org/abs/hep-th/9901085}{{\ttfamily hep-th/9901085}}].

\bibitem{Garousi:2003db}
M.~R. Garousi, \emph{{S matrix elements and closed string tachyon couplings in
  type 0 theory}},
  \href{https://doi.org/10.1016/j.nuclphysb.2004.10.055}{\emph{Nucl. Phys. B}
  {\bfseries 705} (2005) 212}
  [\href{https://arxiv.org/abs/hep-th/0309028}{{\ttfamily hep-th/0309028}}].

\bibitem{Adkins:1983ya}
G.~S. Adkins, C.~R. Nappi and E.~Witten, \emph{{Static Properties of Nucleons
  in the Skyrme Model}},
  \href{https://doi.org/10.1016/0550-3213(83)90559-X}{\emph{Nucl. Phys. B}
  {\bfseries 228} (1983) 552}.

\bibitem{Nelson:1983fn}
P.~C. Nelson and S.~R. Coleman, \emph{{What Becomes of Global Color}},
  \href{https://doi.org/10.1016/0550-3213(84)90013-0}{\emph{Nucl. Phys. B}
  {\bfseries 237} (1984) 1}.

\bibitem{Belavin:1975fg}
A.~A. Belavin, A.~M. Polyakov, A.~S. Schwartz and Y.~S. Tyupkin,
  \emph{{Pseudoparticle Solutions of the Yang-Mills Equations}},
  \href{https://doi.org/10.1016/0370-2693(75)90163-X}{\emph{Phys. Lett. B}
  {\bfseries 59} (1975) 85}.

\bibitem{tHooft:1976snw}
G.~'t~Hooft, \emph{{Computation of the quantum effects due to a
  four-dimensional pseudoparticle}},
  \href{https://doi.org/10.1103/PhysRevD.14.3432}{\emph{Phys. Rev. D}
  {\bfseries 14} (1976) 3432}.

\end{thebibliography}
\providecommand{\href}[2]{#2}\begingroup\raggedright\endgroup
\end{document}